\pdfoutput=1
\documentclass[letterpaper,twocolumn,10pt]{article}
\usepackage{usenix}                                 

\usepackage{amssymb}
\usepackage{booktabs}

\usepackage{xurl}
\usepackage{amsthm,bm,dsfont}
\usepackage{tikz}
\usepackage{graphicx}
\graphicspath{{figures/}{USENIX-2027/figures/}{./}}

\usepackage{xcolor}
\usepackage{xspace}
\usepackage{mathtools}
\usepackage{float}
\usepackage{subcaption}
\usepackage{multirow}
\usepackage{makecell}
\usepackage{tabularx}
\usepackage{enumitem}
\usepackage{stmaryrd}
\usepackage{algorithm}
\usepackage{algpseudocode}
\usepackage{pifont}
\usepackage{marvosym}
\usepackage{tcolorbox}
\usepackage[capitalize]{cleveref}
\crefname{appendix}{Appd.}{Appd.}
\Crefname{appendix}{Appd.}{Appd.}
\crefformat{appendix}{Appd.~#2#1#3}
\Crefformat{appendix}{Appd.~#2#1#3}
\crefname{figure}{Fig.}{Figs.}
\crefname{table}{Tab.}{Tabs.}
\crefname{equation}{Eq.}{Eqs.}
\crefname{algorithm}{Alg.}{Algs.}
\crefname{section}{\S}{\S}
\crefformat{section}{\S#2#1#3}

\definecolor{attackerink}{HTML}{C2185B}   \definecolor{validatorink}{HTML}{1565C0}  \newcommand{\attacker}[1]{\textcolor{attackerink}{\texttt{#1}}}
\newcommand{\validator}[1]{\textcolor{validatorink}{\texttt{#1}}}

\newcommand\authortag[1]{\textcolor{green!80!black}{#1}}
\newcolumntype{Y}{>{\centering\arraybackslash}X}

\setlist[itemize]{leftmargin=*, itemsep=1pt, topsep=1pt, parsep=1pt, label=\large\textbullet}
\setlist[enumerate]{leftmargin=*, itemsep=1pt, topsep=1pt, parsep=1pt}
\algrenewcommand\alglinenumber[1]{\normalsize #1:}
\usepackage{stfloats}

\makeatletter
\providecommand\subtitle[1]{}
\renewcommand\subtitle[1]{\vspace{0.25\normalbaselineskip} \noindent {\textbf{#1.}}}

\newcommand{\nb}[2]{}

\newcommand\xm[1]{}
\newcommand\yj[1]{}
\newcommand\zy[1]{}
\newcommand\todo[1]{}

\newcommand{\assign}{:=}

\newcommand{\cS}{\ensuremath{\mathcal{S}}\xspace}

\newcommand{\dx}{\ensuremath{\Delta x}\xspace}
\newcommand{\dy}{\ensuremath{\Delta y}\xspace}

\newcommand{\txs}{\ensuremath{\mathsf{txs}}\xspace}

\makeatother
 
\newcommand{\blackcircle}[1]{\tikz[baseline=(char.base)]{
        \node[shape=circle, fill=black, text=white, inner sep=1pt] (char) {#1};
    }}

\begin{document}

\date{}

\title{\Large \bf Into a Darker Forest: Unveiling and Quantifying Sandwich Attacks on Solana}

\author{
{\rm Xuanming Liu}$^{\authortag{1}}$$^{,}$$^{\authortag{2}}$,
{\rm Yujing Chen}$^{\authortag{1}}$,
{\rm Zhiyuan Wan}$^{\authortag{1}}$$^{,}$$^{\authortag{2}}$\textsuperscript{$,$\Letter},
{\rm Guangyu Peng}$^{\authortag{1}}$$^{,}$$^{\authortag{2}}$, \\ 
{\rm Chao Hui}$^{\authortag{2}}$, 
{\rm Difan Xie}$^{\authortag{2}}$, 
{\rm Xiaohu Yang}$^{\authortag{1}}$$^{,}$$^{\authortag{2}}$ \\  
$^{\authortag{1}}$The State Key Laboratory of Blockchain and Data Security, Zhejiang University \\
$^{\authortag{2}}$Hangzhou High-Tech Zone (Binjiang) Institute of Blockchain and Data Security \\
{\tt{\{hinsliu, chenyujing, wanzhiyuan, penggy,  yangxh\}@zju.edu.cn}} \\
{\tt{\{huichao, xiedifan\}@bcds.org.cn}} 
}

\maketitle

\begin{abstract}
Among various Maximal Extractable Value (MEV) activities, sandwich attacks are widely regarded as particularly harmful, as attackers profit directly at the expense of their victims.
Solana, a high-throughput and low-fee blockchain, presents a fundamentally different environment for sandwich attackers and their victims compared with Ethereum and other blockchains: it has no public transaction mempool, grants validators full control over transaction ordering, and follows a deterministic block leader schedule. However, the literature on sandwich attacks on Solana remains scarce, leaving this \textit{darker forest} largely underexplored.

This work presents the first systematic study of sandwich attacks on Solana.
Given the complexity of the Solana ecosystem, we first develop a methodology that captures multiple sandwich variants and distinguishes intentional sandwich attackers from high-frequency traders and other coincidental traders.
Applying these techniques to $23.6$ billion transactions from a recent three-month snapshot, we construct a high-confidence dataset of sandwich attacks on Solana.
Our quantitative analysis reveals an active and evolving ecosystem that generated $\$2.8$M in profits during the observation window.
Finally, we propose, for the first time, two mechanisms through which attackers leverage validator privileges to gain an advantage in executing sandwich attacks, accounting for a substantial share of the total profits.
These findings shed light on the actors lurking in Solana's darker forest.

 \end{abstract}

\section{Introduction}
\begin{figure}[!t]
    \centering
    \includegraphics[width=\linewidth]{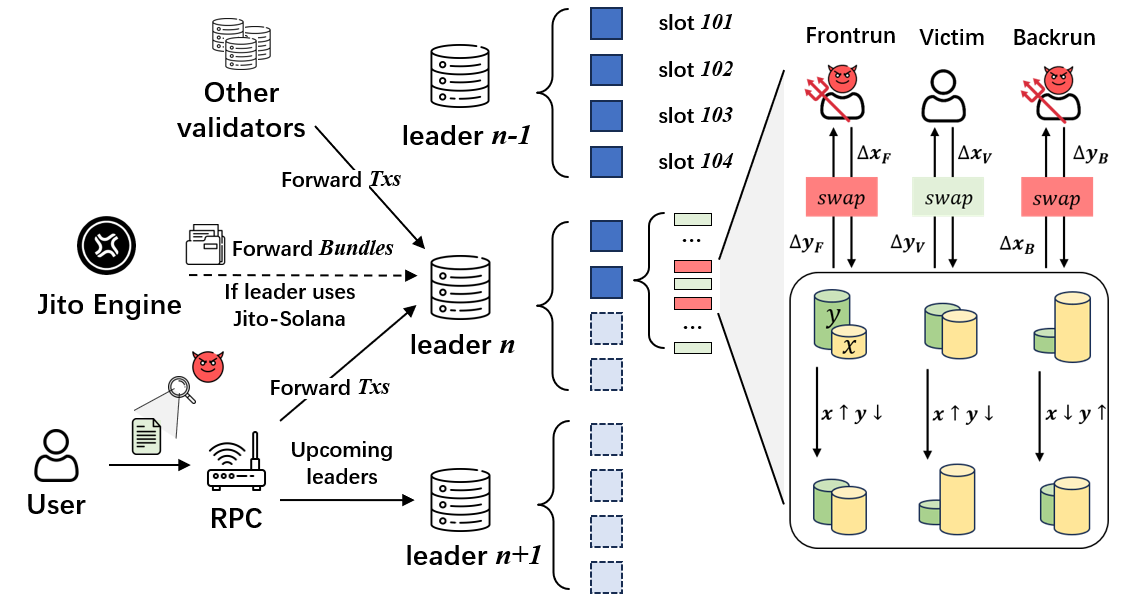}
    \caption{Solana's transaction routing and the mechanics of a sandwich attack. \textit{Left}: transactions reach the current leader through RPC forwarding, inter-validator relay, and Jito bundles. \textit{Right}: the $F$rontrunning transaction pushes the token price up before the $V$ictim transaction executes; the $B$ackrunning transaction then closes the position at the elevated price, yielding a net profit of $\Delta x_B - \Delta x_F$ for the attacker.}
    \label{fig:solana_sandwich}
\end{figure}

The rapid growth of on-chain economic activity, particularly in \textit{Decentralized Finance} (DeFi), has created opportunities for value extraction through transaction ordering.
This phenomenon, commonly referred to as \textit{Maximal Extractable Value} (MEV), has become a significant force shaping blockchain ecosystems and generates tens of millions of dollars in annual revenue~\cite{torres2021frontrunner,qin2022quantifying,weintraub2022flash}.
While some MEV strategies, such as arbitrage, may improve market efficiency, others directly extract value from users.
Among the latter, \textit{sandwich attacks} are the most notorious and harmful form~\cite{zhou2021high}, as attackers profit directly at the expense of victim traders.

A sandwich attack, as illustrated in \cref{fig:solana_sandwich}, occurs when an attacker observes a pending victim transaction that is expected to have a price impact and exploits it by placing adversarial transactions immediately before and after the victim transaction.
In a canonical case, the attacker first buys the asset before the victim's transaction, causing the victim to execute at a worse price.
After the victim's transaction further increases the price, the attacker sells the asset to close its position and capture the resulting spread.
A carefully constructed sandwich attack can target multiple victims within a single execution, potentially causing substantial losses to traders~\cite{wang2022impact}.
Public dashboards further suggest that sandwich attacks continue to generate significant profits on Ethereum~\cite{EigenphiSandwich}, underscoring their persistence and harmful impact on users.

Solana has emerged as another major DeFi platform, offering substantially higher transaction throughput than Ethereum and supporting large DeFi trading volumes~\cite{DefillamaSolana}.
At the same time, it presents a fundamentally different environment for sandwich attacks.
Most importantly, Solana has \textit{no public mempool}: pending transactions are not broadcast to a public transaction pool, but are instead forwarded through non-public channels to the current block-producing validators, known as leaders.
Since transaction \textit{visibility} is central to executing sandwich attacks, this design has contributed to the common perception that such attacks should be less feasible on Solana than on blockchains with public mempools.

Nevertheless, recent community reports and public trackers~\cite{helius2024mevreport,b91bot2024solana,cryptorank2024solanamempool,reddit2024newsandwich} suggest a counterintuitive picture: sandwich attacks on Solana remain active and, in some cases, highly profitable.
Reported incidents include a single attacker earning over \$1M within one month, attacks evolving into new forms, and cases allegedly involving validator-side assistance.
Despite active mitigation efforts by the Solana community, these attacks have remained persistent~\cite{jitoBlackList,reddit2024jitoshutmempool}.
To date, the only academic study specifically examining sandwich attacks on Solana focuses on attacks executed through Jito bundles~\cite{gerzon2025jitomev}.
However, this captures only the visible tip of the iceberg; we still lack a systematic understanding of how sandwich attacks manifest on Solana, including how prevalent and profitable they are, what patterns they follow, and which actors or infrastructure roles are associated with them.

Closing this gap is challenging because Solana violates several assumptions underlying prior Ethereum-oriented MEV analyses~\cite{torres2021frontrunner,qin2022quantifying,weintraub2022flash}.
First, unlike in Ethereum's attack model, transaction visibility and ordering power on Solana are highly asymmetric across network participants: pending transactions are visible only to a limited set of actors through non-public channels, while ordering power is concentrated in scheduled leaders.
Second, Ethereum sandwich attacks often exhibit a clear frontrun--victim--backrun sequence within a single block, whereas Solana's multi-slot leader design allows sandwich attacks to span multiple consecutive slots or blocks.
Finally, Solana's extremely high throughput creates dense transaction activity, making coincidental sandwich-shaped patterns more common and thereby complicating accurate detection.
Together, these differences make Solana a \textit{darker forest}.

\subsection{Our Contributions}

We conduct the first systematic study of Solana sandwich attacks to shed light on this darker forest.

Although prior studies~\cite{qin2022quantifying,torres2021frontrunner} have developed Ethereum sandwich detection heuristics, they cannot be directly applied to Solana due to two key differences.
First, Solana's design and ecosystem give rise to sandwich variants that existing heuristics cannot capture, as recent community reports also suggest~\cite{reddit2024newsandwich}.
We focus on two major classes: (1)~cross-block sandwiches spanning multiple slots and (2)~sandwiches with modified structures, which we classify in \cref{sec:new-sandwich-variants}.
Second, Solana's high throughput generates a large number of sandwich-like patterns, many of which actually result from benign activities such as high-frequency trading.
Therefore, accurate detection requires both broader variant coverage and intent recognition.

To address these challenges, we develop a two-phase framework for Solana sandwich detection (\cref{sec:detect-sandwich}).
At the instance level, we generalize prior heuristics to capture both textbook sandwiches and Solana-specific variants.
At the attacker level, we attribute detected sandwiches to entities and distinguish intentional attackers from coincidental traders using signals including Jito bundle usage, sustained attack activity, transaction visibility, and ordering capability.
Applying this framework to $23.6$ billion transactions over a 90-day window, we construct a high-confidence dataset containing $286$K sandwiches executed by $322$ attackers.
Due to the lack of ground truth, we validate our methodology through both internal manual analysis and comparisons with external data sources.

Using this dataset, \cref{sec:measure-sandwich} presents the first large-scale measurement of the Solana sandwich ecosystem.
Our measurement reveals that sandwich attacks on Solana are persistent, profitable, and diverse:
detected attacks extract approximately $\$2.8$M over the measurement period, with profits highly concentrated among a small number of high-efficacy attackers.
Contrary to the bundle-centric view in prior work, Jito bundles no longer dominate sandwich execution on Solana.
While traditional in-block sandwiches remain the largest profit source, cross-block sandwiches also contribute a substantial fraction of attacks and extracted value.
We further identify attackers specializing in structural variants, which achieve high profitability while remaining relatively stealthy, suggesting that attackers actively adapt to existing detection mechanisms.
Moreover, the ecosystem is highly dynamic, with attackers frequently rotating addresses and changing strategies.

Finally, in \cref{sec:attacker-and-validator}, we investigate the relationship between sandwich attackers and Solana validators.
Solana validators occupy a privileged position in the ecosystem: they can observe routed transactions and determine transaction ordering when serving as leaders.
We propose two mechanisms through which attackers can leverage validator privileges to execute sandwiches more efficiently.
To examine whether these mechanisms exist in practice, we develop a methodology for measuring attacker--validator associations.
Empirically, we find that three attacker teams show abnormally strong associations with some validators, consistent with the proposed mechanisms. These teams include the three most profitable attackers, which collectively account for approximately $30\%$ of extracted profit.
Although these findings do not provide direct evidence of validator collusion, they still show that, on Solana, removing global transaction visibility through the absence of a public mempool does not eliminate sandwich risk, but may instead shift it toward actors with privileged access to transaction routing and ordering.

In summary, the contributions of this work are as follows:
\begin{itemize}
    \item We develop a two-phase sandwich detection framework that can capture variants observed on Solana, such as cross-block sandwiches, without confusing them with benign activity. Its second phase, attacker-level intent recognition, identifies malicious sandwich activity accurately.

    \item We construct the first high-confidence dataset of sandwich attacks on Solana. With this dataset, we present a comprehensive analysis of a recent snapshot of the Solana sandwich ecosystem, revealing its scale, profitability, diverse execution strategies, and evolution during this period. The sandwich attackers in our dataset extracted $\$2.8$M from Solana users within three months.
    
    \item We propose two validator-associated sandwich attack mechanisms and identify empirical evidence consistent with them through attacker--validator association analysis.
    
    \item We open-source both the implementation and the dataset to facilitate future research.
\end{itemize}

\begin{tcolorbox}[colback=white,colframe=black,boxrule=1pt,arc=1.5mm,left=4pt,right=4pt,top=2pt,bottom=2pt]
\textbf{Responsible disclosure.} 
For ethical reasons, we disclosed our findings, including the methodology, the dataset, and suggested mitigations, to the Solana Foundation and to infrastructure providers such as BlockRazor. Because some of these mitigations are still being deployed and tested, we describe them only at a high level.
\end{tcolorbox}

\section{Background}

\subsection{The Solana Blockchain} \label{sec:background-1}

We provide an overview of Solana's operational mechanisms relevant to sandwich attacks; we refer to~\cite{solana2024} for details.

\subtitle{Validators and consensus} The Solana blockchain is a global network of distributed P2P nodes, known as \textit{validators}, operating under a Proof-of-Stake consensus mechanism.
Validators are responsible for verifying transactions and producing the blocks that constitute the blockchain.
Anyone can operate a validator; however, only validators that \textit{stake} a certain amount of the native \$SOL token are eligible to participate in the consensus protocol~\cite{SolanaValidatorEconomics}.
A validator's influence in consensus is determined by its amount of staked \$SOL: voting power is stake-weighted, and validators with larger stakes are proportionally more likely to be selected as block proposers.

\subtitle{Epochs, slots, and leaders}
A \textit{slot} is the fundamental unit of time for block production and is currently set to 0.4 seconds. Every 432{,}000 slots form an \textit{epoch}, corresponding to roughly two days. For each epoch, a deterministic \textit{leader schedule} is determined before the epoch begins, assigning each slot to a \textit{leader} validator responsible for ordering transactions and proposing the corresponding block. Importantly, leader assignments are organized into \textit{leader rotations}, each typically consisting of four consecutive slots: a selected leader therefore produces four blocks in a row (\textasciitilde{}1.6~s) and may produce additional blocks if re-elected for the subsequent rotation. Unlike Ethereum, where each block has an independent proposer that typically delegates block construction to an external builder~\cite{yang2025builder}, a Solana leader independently determines the contents of its blocks. Moreover, multi-slot leadership enables a single leader to make transaction-ordering decisions across multiple consecutive blocks within its rotation.

\subtitle{Transaction routing}
\cref{fig:solana_sandwich} illustrates the lifecycle of a transaction on Solana. A signed transaction is first submitted to an \textit{RPC node}~\cite{rpc2025}, which serves as a gateway to the network. Unlike Ethereum, where transactions are gossiped across the network and placed in a public mempool until they are included in a block, Solana routes transactions \textit{directly} to leaders through the \textit{Gulf Stream} protocol~\cite{solana2024}. Specifically, RPC nodes and validators will forward each transaction to the current leader as well as several preceding and upcoming leaders in the leader schedule. The current leader then selects transactions received from RPC nodes and other validators for inclusion in its block. Consequently, Solana does \textit{not} maintain a public mempool, and a pending transaction is visible only to a limited set of RPC nodes and validators.

\subtitle{Jito and bundles}
Jito~\cite{Jito} is an important infrastructure component in the Solana ecosystem. Its core feature is the \textit{bundle} mechanism, which allows users to submit a group of transactions for \textit{atomic} inclusion in a specified order, without interleaving with unrelated transactions. Specifically, Jito maintains a modified Solana validator client, \textit{Jito-Solana}, which is currently adopted by over $97\%$ of staked validators~\cite{JitoValidators}. A user packages one or more transactions together with a \textit{tip} into a bundle and submits it to the Jito \textit{Block Engine}, which conducts an auction and prioritizes bundles based on their tips. Winning bundles are then forwarded to the upcoming Jito-Solana leader, which includes them atomically and in the submitted order. As a neutral infrastructure provider, Jito is generally assumed not to leak submitted transactions.

\subsection{Programs, Tokens and DeFi on Solana}
\label{sec:background-2}

\subtitle{Programs and SPL tokens}
Like Ethereum smart contracts, Solana \textit{programs}~\cite{SolanaProgram} are accounts containing executable code that underpin tokens, DeFi protocols, and other on-chain applications.
Tokens on Solana follow the \textit{Solana Program Library} (SPL) standard, under which a shared SPL Token Program manages the per-holder balances of all SPL tokens.
Importantly, once a transaction is finalized, both the invoked program instructions and the pre- and post-transaction balances of SPL tokens and native \$SOL for all involved accounts are recorded on-chain~\cite{SolanaTxExample}. This information allows the semantics of token swaps, including the DEX used, token pairs, and executed amounts, to be reconstructed.

\subtitle{DEXes and AMMs}
On Solana, \textit{decentralized exchanges} (DEXes), such as Raydium~\cite{raydium} and Pump.fun~\cite{pumpfun}, enable SPL-token swaps through \textit{automated market makers} (AMMs)~\cite{uniswapAMM}.
Each AMM maintains a \textit{liquidity pool} for a token pair $(X, Y)$ with reserves $x$ and $y$, and determines swap prices according to a pool-specific pricing function~\cite{xu2023sok}.
The most common design is the \textit{constant-product market maker} (CPMM), which preserves the invariant $k = x \cdot y$ across swaps. Specifically, a trade that deposits $\dx$ units of token~$X$ receives a unique amount $\dy$ of token~$Y$ satisfying $(x + \dx)(y - \dy) = k$.\footnote{For simplicity, we omit pool fees, which are collected by the protocol and in practice reduce the tradable portion of $\dx$ by $0.25\%$--$1\%$.}
The resulting execution price $\dx/\dy$ therefore exceeds the pre-swap spot price $x/y$, and this difference is referred to as \textit{slippage}.

\subtitle{Slippage protection}
Because the pool state may change between the time a user constructs a swap and the time the trade is executed, traders typically specify a \textit{slippage tolerance} for each swap instruction (e.g., $1\%$).
The DEX translates this tolerance into an explicit execution threshold (the minimum $\dy$ to be received or, equivalently, the maximum $\dx$ to be spent) and passes it as a parameter to the program. If execution would violate this threshold, the swap reverts.

\subsection{MEV and Sandwich Attacks}
\label{sec:background-3}

\textit{Maximal Extractable Value} (MEV)~\cite{daian2020flash} refers to the profit that a blockchain actor can extract by strategically ordering, inserting, or censoring transactions within a block.
Among common forms of MEV, \textit{sandwich attacks} are particularly harmful to end users, as the attacker's profit is extracted directly at the expense of the victim~\cite{yang2024sok}.

\subtitle{Textbook sandwich}
In its canonical form~\cite{zhou2021high,torres2021frontrunner,qin2022quantifying}, illustrated in~\cref{fig:solana_sandwich}, a sandwich attack $\mathcal{S}$ on a CPMM pool $(X, Y)$ with reserves $(x, y)$ proceeds as follows.
Upon observing a pending victim transaction $T_V$ that deposits $\dx_V$ of $X$, the attacker submits a \textit{frontrunning} transaction $T_F$ immediately before $T_V$, swapping $\dx_F$ of $X$ for $\dy_F$ of $Y$ at the pre-inflation price, followed by a \textit{backrunning} transaction $T_B$ immediately after $T_V$, swapping $\dy_B$ of $Y$ back for $\dx_B$ of $X$ at the elevated price. All three transactions execute in close succession within the same block~\cite{qin2022quantifying}.
When $\dy_B \approx \dy_F$, the attacker's position in token~$Y$ is effectively closed, leaving a net profit of $\dx_B - \dx_F \ge 0$ in token~$X$.
We formalize these state transitions and derive the attacker's profit, the victim's loss, and the optimal frontrun size in \cref{app:sandwich-math}.

\section{Data Collection} \label{sec:data-collection}

\subtitle{Blocks and transactions on Solana}
We collect block and transaction data from a full Solana RPC node. For each slot, we record the corresponding block, its leader, and the list of included transactions. For each valid, non-voting transaction, we further extract (i)~the transaction signature, (ii)~its position within the block, (iii)~the signer, (iv)~the invoked program instructions, and (v)~the pre- and post-transaction SPL-token and native-\$SOL balances of all involved accounts (\cref{sec:background-2}), which together allow us to reconstruct the transfer and swap activities involved in each transaction.

\subtitle{Transactions in Jito bundles}
We collect Jito bundle data through an undocumented endpoint~\cite{JitoSlotBundlesAPI} that returns all bundles within a specified slot. Since Jito does not provide an official API for accessing historical bundle data, this is, to the best of our knowledge, the only available approach for constructing a complete Jito bundle dataset. Specifically, we query the endpoint slot by slot to ensure comprehensive bundle coverage. For each bundle, we record the included transactions, their submission order, and the associated tip payment.

\subtitle{Auxiliary data}
Three auxiliary datasets support our subsequent analyses. (i)~\emph{Token prices}: we obtain per-token USD price snapshots from the \textit{Moralis} Price API~\cite{MoralisPriceAPI}, which we use to aggregate profits denominated in heterogeneous SPL tokens. At the time of writing, \$SOL was priced at approximately \$80. 
(ii)~\emph{Validator metadata}: we collect validator identities, stake amounts, and other metadata from \textit{Stakewiz}~\cite{Stakewiz}.
(iii)~\textit{Sandwiched.me} is currently the only source of Solana sandwich attack data that we are aware of, but it does not release a public dataset. We therefore recover its recent detection results through an undocumented endpoint~\cite{SandwichmeAPI} and use them as an external validation dataset.
 
\section{Sandwich Variants on Solana} \label{sec:new-sandwich-variants}

\begin{figure}[t]
    \centering
    \includegraphics[width=\linewidth]{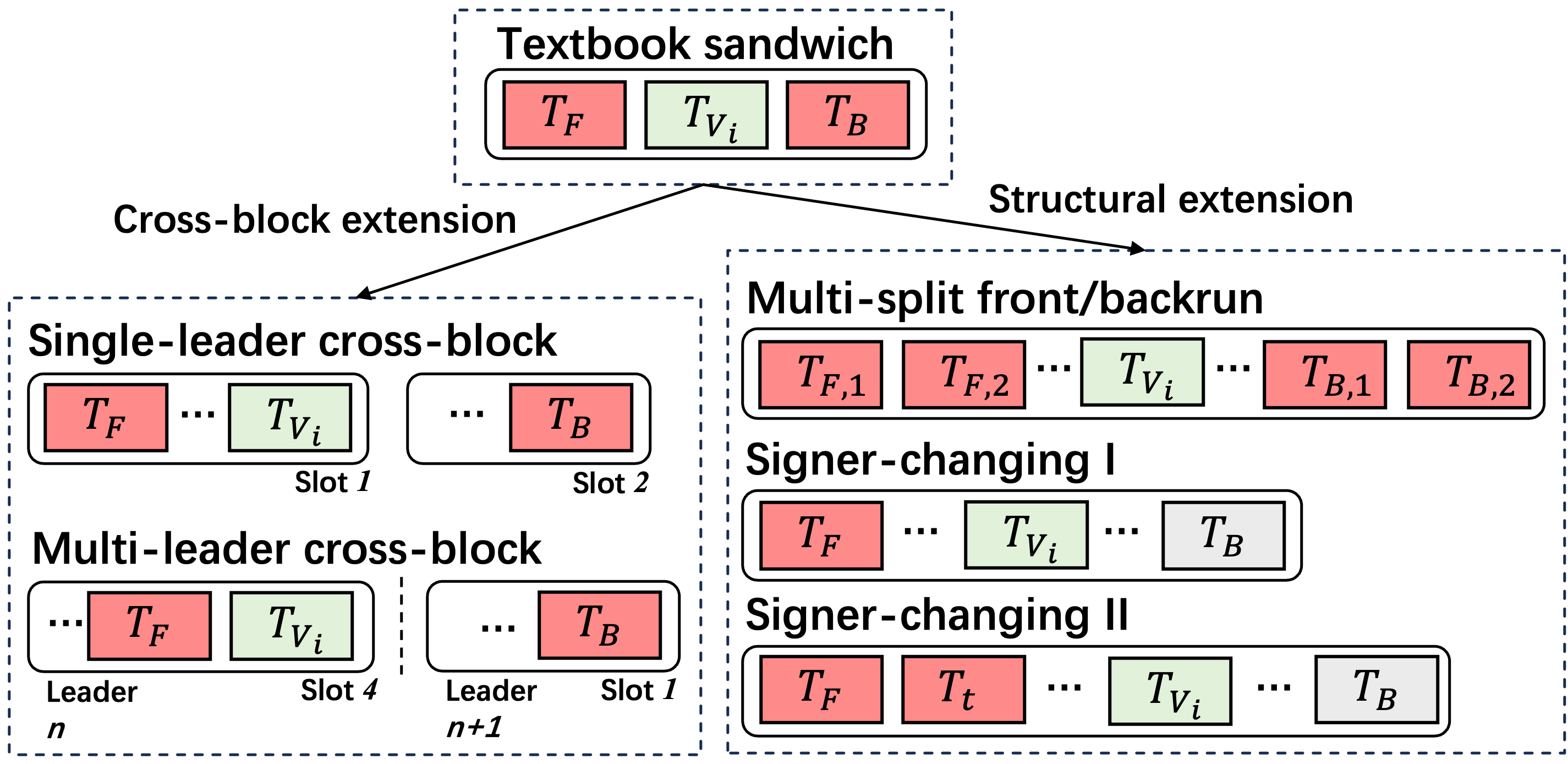}
    \caption{Sandwich attack variants on Solana studied in this work, none of which are captured by prior heuristics. Different colors indicate transactions signed by different signers.}     
    \label{fig:sandwich_types}
\end{figure}

\subsection{Textbook Sandwich and Heuristics} \label{sec:previous-heuristic}

We briefly review prior detection heuristics for Ethereum~\cite{torres2021frontrunner,qin2022quantifying,weintraub2022flash,ferreira2024rolling}, which share a common structure: given a sequence of transactions, a group consisting of one frontrunning transaction $T_F$, one backrunning transaction $T_B$, and one or more victim transactions $T_V$ is flagged as a sandwich if the following conditions hold:
\begin{itemize}
    \item \textbf{H1.} $T_F$, $T_V$, and $T_B$ appear in the same block, and in the exact order $T_F < T_V < T_B$.
    \item \textbf{H2.} $T_F$, $T_V$, and $T_B$ trade on the same AMM pool and token pair $(X,Y)$; $T_F$ and $T_V$ swap $X\!\to\!Y$, while $T_B$ swaps $Y\!\to\!X$. The amounts of $Y$ acquired in $T_F$ and sold in $T_B$ are close, i.e., $\frac{|\Delta y_F - \Delta y_B|}{\max(\Delta y_F, \Delta y_B)} < \epsilon$ for a small threshold $\epsilon$.
    \item \textbf{H3.} $T_F$ and $T_B$ share the same signer, which is distinct from the signer of $T_V$. \cite{qin2022quantifying} is the sole exception, allowing $T_F$ and $T_B$ to be signed by different addresses.
\end{itemize}

\textbf{H1} captures the positional pattern in which $T_F$ and $T_B$ bracket a victim transaction within a single block. \textbf{H2} requires the attacker to close its exposure to token~$Y$ and realize a profit of $\Delta x_B - \Delta x_F$ (\cref{app:sandwich-math}).
Finally, \textbf{H3} links the two adversarial transactions to a single actor and serves as the primary safeguard against false positives~\cite{torres2021frontrunner,weintraub2022flash}. For volatile token pairs, unrelated swaps in opposite directions can frequently satisfy \textbf{H1} and \textbf{H2} by coincidence. Without \textbf{H3}, the detection is particularly prone to false positives on a high-throughput blockchain such as Solana.

\subsection{Beyond Textbook Sandwich Attacks} \label{sec:sandwich-variants}
Below, we consider sandwich variants on Solana along two extension axes, as illustrated in \cref{fig:sandwich_types}.

\subtitle{Cross-block extension}
An attacker may place $T_F$ and $T_B$ in different blocks to form \textit{cross-block sandwiches}, in contrast to textbook sandwiches where both transactions appear in the same block.
This pattern violates \textbf{H1} and is therefore missed by prior heuristics.
Cross-block sandwiches have two subtypes: (i)~\textit{single-leader} sandwiches, where $T_F$ and $T_B$ are produced by the same leader, and (ii)~\textit{multi-leader} sandwiches, where they are produced by different leaders.

Prior studies of MEV on Ethereum~\cite{torres2021frontrunner,qin2022quantifying} note that cross-block sandwiches may exist, but their heuristics cannot detect them. Other studies find no evidence of deliberate multi-block MEV on Ethereum~\cite{stichler2025does} or describe cross-block sandwiches as rare on Ethereum rollups~\cite{gogol2026servesandwichmevattacks}.
On Ethereum, the per-slot proposer schedule and proposer--builder separation mechanism~\cite{yang2025builder} may limit opportunities for cross-block sandwiches.
In contrast, a Solana leader produces four consecutive slots within a leader rotation and controls transaction ordering throughout them, creating natural opportunities for cross-block sandwiches.
We aim to detect cross-block sandwiches systematically and characterize their prevalence on Solana.
Attackers may also use cross-block sandwiches to capture more victim transactions and increase profit.
However, increasing the gap between $T_F$ and $T_B$ exposes attackers to unrelated opposite-direction swaps (i.e., $Y$ to $X$ trades), which push pool prices against them and reduce profit.

\subtitle{Structural extension}
As reported by the community~\cite{reddit2024newsandwich}, an attacker may alter the textbook sandwich structure to evade detection. We identify two such patterns on Solana.

\subtitle{\blackcircle{\scriptsize 1}~Multi-split}
An attacker may split the textbook frontrunning or backrunning transaction into $k \ge 2$ smaller transactions in the same direction, signed by the same address, such that $T_F$ (resp., $T_B$) becomes a set $\{T_{F,1}, \dots, T_{F,k}\}$ satisfying $\sum_i \Delta y_{F,i} \approx \sum_j \Delta y_{B,j}$. No individual frontrun--backrun pair satisfies the amount constraint in \textbf{H2}; only the aggregate does. As a result, prior detectors that match frontrunning and backrunning transactions one-to-one may miss this attack pattern.

\subtitle{\blackcircle{\scriptsize 2}~Signer-changing}
An attacker may have $T_F$ and $T_B$ signed by distinct signer addresses, causing the sandwich to violate \textbf{H3}.
On Solana, this can be realized in two practical ways.
The first uses the \texttt{ApproveChecked} instruction~\cite{SolanaApprove}, which allows an SPL token-account owner $o$ to delegate authority to two addresses $(s_F, s_B)$.
An attacker can therefore have signer $s_F$ authorize $T_F$ and signer $s_B$ authorize $T_B$.
At the signer level, the two transactions appear to be unrelated trades; however, both operate on assets owned by the same account owner $o$.
This discrepancy makes signer-level attribution insufficient: the linkage is hidden at the transaction-signer layer but remains visible at the token-account ownership layer.

The second approach is to insert an intermediate transaction between $T_F$ and $T_B$ that transfers $\Delta y_F$ of token~$Y$ from owner $o_F$ to a distinct owner $o_B$. In this case, the canonical position closure is no longer reflected in the balance changes of a single owner, but is instead mediated by an intermediate token transfer. This makes the cross-signer linkage less directly observable than in the delegated-authority case.

Note that simply dropping \textbf{H3} would inflate false positives, as unrelated opposite-direction trades may satisfy \textbf{H1} and \textbf{H2} by coincidence. The key challenge is therefore to establish reliable mechanisms for linking signers.

\section{Detecting Sandwich Attacks} \label{sec:detect-sandwich}
\begin{figure}[t]
    \centering
    \includegraphics[width=\linewidth]{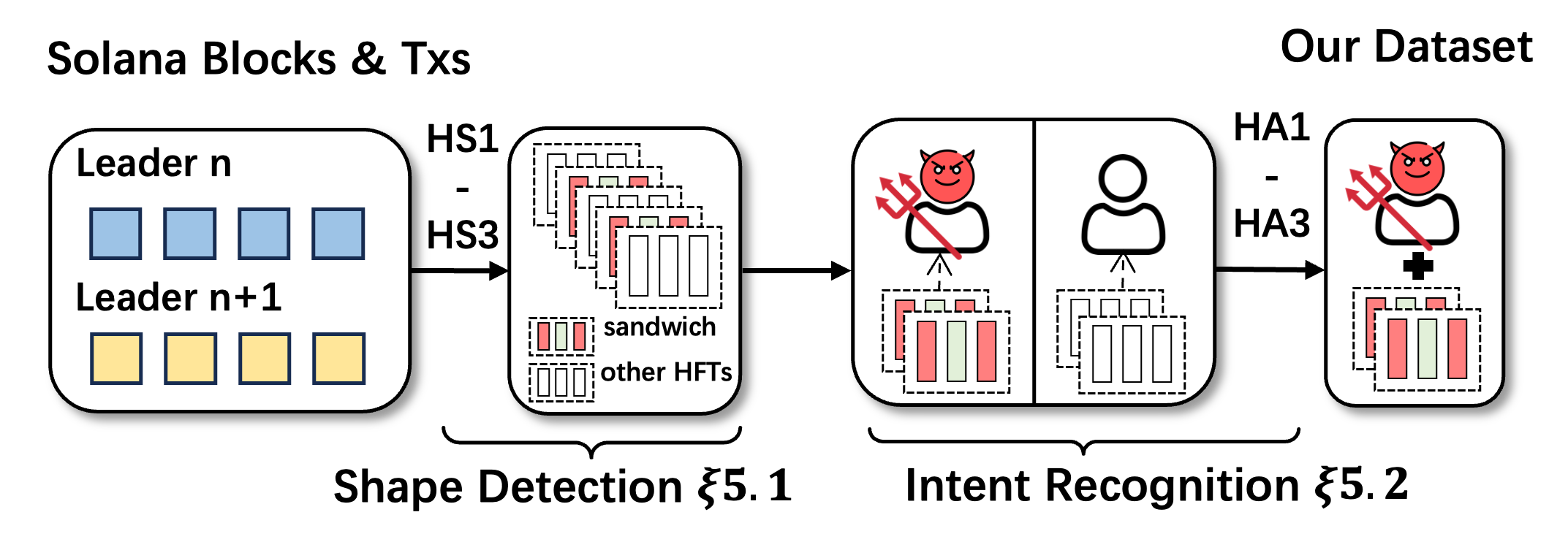}
    \caption{Illustration of our detection methodology.}
    \label{fig:our_workflow}
\end{figure}

In the following, we present our detection methodology as a two-phase framework:
(1)~At the sandwich-instance level, we generalize prior heuristics \textbf{H1--H3} into \textbf{HS1--HS3} to capture the structural patterns of the sandwich variants introduced above.
(2)~To mitigate the many sandwich-shaped but benign activities on Solana, we then move to the sandwich-attacker level, where we attribute candidate ``sandwiches'' to their actors (i.e., potential attackers) and apply heuristics \textbf{HA1--HA3} to assess adversarial intent. This enables us to identify high-confidence sandwich attackers and construct our final dataset.
Our workflow is illustrated in \cref{fig:our_workflow}.

\subsection{Sandwich-level Shape Detection} \label{sec:shape-detection}

At the sandwich-instance level, we use generalized heuristics \textbf{HS1--HS3} to capture patterns resembling textbook sandwiches or the variants introduced. Intuitively, \textbf{HS1} replaces the ``same block'' constraint in \textbf{H1} with an ordering window spanning $w \geq 1$ consecutive blocks; \textbf{HS2} replaces the single-transaction amount match in \textbf{H2} with an aggregate amount match over sets of transactions; and \textbf{HS3} replaces the ``same signer'' constraint in \textbf{H3} with signer-linking mechanisms.

Formally, we define $T_F = \{T_{F,1}, \dots, T_{F,k_F}\}$ as the \textit{frontrunning set}, consisting of $k_F \geq 1$ frontrunning transactions, and $T_B = \{T_{B,1}, \dots, T_{B,k_B}\}$ as the \textit{backrunning set}, defined analogously. $T_V$ denotes one or more victim transactions.
For two disjoint transaction sets $A$ and $B$, we write $A < B$ if every transaction in $A$ appears before every transaction in $B$.
The generalized heuristics are as follows:

\begin{itemize}
    \item \textbf{HS1.} All transactions in $T_F \cup T_V \cup T_B$ fall within the same ordering window, with positions satisfying $T_F < T_V < T_B$. Both $T_F$ and $T_B$ may contain multiple transactions, and consecutive transactions within either set are separated by at most $t$ positions, where $t$ is a given parameter.
    \item \textbf{HS2.} All transactions trade on the same AMM pool for $(X,Y)$; transactions in $T_F$ and $T_V$ swap $X\!\to\!Y$, while transactions in $T_B$ swap $Y\!\to\!X$. The aggregate amounts of $Y$ bought in $T_F$ and sold in $T_B$ satisfy $\frac{|\sum \dy_F - \sum \dy_B|}{\max(\sum \dy_F, \sum \dy_B)} < \epsilon$.
    \item \textbf{HS3.} $T_F$ and $T_B$ are linked to a common attacker through at least one of the following mechanisms: (i)~a common signer across all transactions in $T_F$ and $T_B$; (ii)~a common token-$Y$ owner that acquires $Y$ in $T_F$ and sells $Y$ in $T_B$; or (iii)~a \textit{bridge transfer} positioned strictly between $T_F$ and $T_B$ that transfers approximately $\sum \dy_F$ of $Y$ from an owner that acquires $Y$ in $T_F$ to an owner that sells $Y$ in $T_B$. The signers of $T_V$ are distinct from those of $T_F \cup T_B$.
\end{itemize}

The textbook heuristics \textbf{H1--H3} are recovered with $k_F = k_B = 1$, $w = 1$, and rule~(i) of \textbf{HS3}. Cross-block sandwiches use $w > 1$; multi-split sandwiches use $k_F + k_B > 2$; and signer-changing sandwiches use rule~(ii) or~(iii) of \textbf{HS3}.

On Solana, each heuristic is instantiated using data recorded in finalized blocks.
To capture both single-leader and multi-leader cross-block sandwiches, \textbf{HS1} defines the ordering window as the leader rotations of two adjacent leaders, corresponding to $w = 8$ slots in the common case, and $w=4k$ for some $k\ge 2$ when a leader is re-elected.
For \textbf{HS2}, each transaction's AMM pool $p$, token pair $(X,Y)$, swap direction, and amounts $\dx,\dy$ are reconstructed from its pre- and post-transaction token balances together with the invoked programs and instructions, all of which are recorded on-chain for finalized transactions.
For \textbf{HS3}, signer information and token-account ownership are obtained directly from each transaction. To capture signer-changing sandwiches, rule~(iii) identifies transfers that appear either as inner instructions within $T_F$ or $T_B$, or as standalone transactions positioned between them.

For better understanding, the complete sandwich-instance-level detection procedure is provided in \cref{app:algorithm}.

\subsection{Attacker-level Intent Recognition} \label{sec:intent-detection}

The instance-level detection captures sandwich attack footprints, but these alone are insufficient on Solana: dense high-frequency trading and cross-block ordering windows can produce many sandwich-like patterns that do not necessarily indicate clear adversarial intent. We therefore move from individual instances to identifying sandwich attackers.

\subtitle{Attributing to entities} We first attribute the ``sandwich instances'' identified in \cref{sec:shape-detection} to signing entities, which may include both genuine sandwich attackers and other HFT traders. For sandwiches in which $T_F$ and $T_B$ share the same signer, that signer directly defines the entity. For signer-changing sandwiches (\cref{sec:sandwich-variants}), where a single entity may control multiple signers, we link the signers of $T_F$ and $T_B$ within the same sandwich to form a single entity.

\subtitle{Intent signals} 
To distinguish sandwich attackers from other HFT traders, we design intent signals based on differences in their capabilities and incentives, summarized into four signals.

\subtitle{\blackcircle{\scriptsize 1}~Jito bundle signal}
A sandwich is called a Jito \textit{bundle sandwich} if $T_F$, $T_V$, and $T_B$ are included in order within the same Jito bundle and atomically submitted on-chain. Such a pattern provides direct evidence that the attacker captured the victim transaction and intentionally constructed the sandwich, rather than merely matching a sandwich-like shape by coincidence. We therefore classify any entity with at least one bundle sandwich as an intentional sandwich attacker.

For other entities without bundle sandwiches, we rely on the remaining three signals, which capture their economic incentives and execution capabilities from historical statistics, to determine whether they are intentional sandwich attackers.

\subtitle{\blackcircle{\scriptsize 2}~Economic signal}
Sandwich attacks on Solana are sophisticated and costly to execute, and only sufficiently incentivized attackers are likely to sustain them over time. We therefore expect an intentional attacker to (i) operate at a non-trivial frequency and (ii) achieve a high \textit{win rate} to maintain consistent profitability, reflecting sustained economic incentives for conducting sandwich attacks. These properties help distinguish intentional attackers from coincidental traders.

Furthermore, we use two additional signals to distinguish sandwich attackers from other strategic traders, corresponding to two capabilities that genuine sandwich attackers possess but other strategic traders typically do not: (i) transaction-visibility and (ii) transaction-ordering advantage.

\subtitle{\blackcircle{\scriptsize 3}~Slippage consumption signal}
A sandwich attacker has transaction visibility, allowing it to observe a victim $T_V$ and its slippage tolerance (\cref{sec:background-2}). As Zhou et al.~\cite{zhou2021high} note, a rational attacker will increase the price impact of $T_F$ until $T_V$ executes at the worst rate permitted by its slippage tolerance (\cref{app:sandwich-math}). We capture this behavior using the \textit{slippage consumption} of each victim and sandwich.
Without loss of generality, consider a sandwich $\cS$ targeting victims $\{T_{V,i}\}$, where each victim specifies a minimum output $\dy^{\min}_{V,i}$ as its slippage tolerance (the input-constrained case is analogous). Let $\dy_{V,i}$ denote the actual amount of $Y$ received by $T_{V,i}$. We define
\[
\mathsf{SC}(T_{V,i}) \assign \frac{\dy^{\min}_{V,i}}{\dy_{V,i}} \in [0,1],
\qquad
\mathsf{SC}(\cS) \assign \max\nolimits_i \mathsf{SC}(T_{V,i}).
\]
Victims and sandwiches without explicit slippage tolerance are excluded. We take the maximum because one victim's slippage tolerance will be exhausted first.

For an entity $e$, we average $\mathsf{SC}(\cS)$ across its sandwiches to obtain $\overline{\mathsf{SC}}_e$. A high $\overline{\mathsf{SC}}_e$ indicates that the entity can consistently observe victims' slippage tolerances and drive them close to depletion, suggesting a strong capability to observe victim transactions that other strategic traders typically lack.

\subtitle{\blackcircle{\scriptsize 4}~Position gap signal} 
A sandwich attacker can control or influence transaction ordering to ensure that its frontrunning transaction $T_F$ lands strictly before and as close as possible to the victim transaction $T_V$, reducing the chance that intervening opposite-direction transactions reverse the price movement and erode its profit. It can then choose an appropriate time to close the position with a backrunning transaction $T_B$.

For a sandwich, we define the \textit{frontrunning gap} $\mathsf{FG}$ as the distance from $T_F$ to the first $T_V$, which captures how tightly $T_F$ frontruns $T_V$. Let $\mathrm{pos}$ denote the position of a transaction within a block, and let $\mathrm{len}(s)$ denote the number of transactions in block~$s$. For an in-block sandwich, $\mathsf{FG} \assign \mathrm{pos}(T_V) - \mathrm{pos}(T_F)$. For a cross-block sandwich, given $T_F$ in block $s_F$ and $T_V$ in block $s_V$, we define $\mathsf{FG} \assign \sum_{s_F \leq s < s_V} \mathrm{len}(s) + \mathrm{pos}(T_V) - \mathrm{pos}(T_F)$. For each entity $e$, we use $\widetilde{\mathsf{FG}}_e$ to denote the median frontrunning gap across all of its sandwiches, reducing the influence of possible outliers. A smaller $\widetilde{\mathsf{FG}}_e$ indicates a stronger transaction-ordering capability.

\subtitle{Attacker-level heuristics} Formally, let $n_e$ denote the number of sandwiches associated with entity $e$, and let $w_e$ denote its win rate (i.e., the fraction of its sandwiches with $\dx_B > \dx_F$). We use the following heuristics \textbf{HA1--HA3} to classify an entity as a genuine sandwich attacker if it satisfies either \textbf{HA1} or all of \textbf{HA2--HA3}, where $n_{\min}$, $w_{\min}$, $\overline{\mathsf{SC}}_{\min}$, and $\widetilde{\mathsf{FG}}_{\max}$ are predefined thresholds:

\begin{itemize}
    \item \textbf{HA1.} $e$ has executed at least one bundle sandwich.
    \item \textbf{HA2.} $e$ has conducted a large number of sandwich attacks and achieved a high win rate, i.e., $n_e \ge n_{\min}$ and $w_e \ge w_{\min}$.
    \item \textbf{HA3.} $e$ demonstrates transaction visibility and transaction-ordering capabilities, i.e., $\overline{\mathsf{SC}}_e \ge \overline{\mathsf{SC}}_{\min}$ and $\widetilde{\mathsf{FG}}_e \le \widetilde{\mathsf{FG}}_{\max}$.
\end{itemize}

\subsection{Implementation and Evaluation} \label{sec:micro-benchmark}

\begin{table}[t]
    \centering
    \small
    \setlength{\tabcolsep}{4pt}
    \renewcommand{\arraystretch}{1.15}
    \caption{Parameter settings of our detection framework.}
    \label{tab:parameter_selection}
    \begin{tabularx}{\columnwidth}{@{}>{\centering\arraybackslash}l >{\centering\arraybackslash}X >{\centering\arraybackslash}c >{\centering\arraybackslash}r@{}}
        \toprule
        Notation & Meaning & Used in & Value \\
        \midrule
        $t$        & Position gap within $T_F$ or $T_B$   & \textbf{HS1} & $100$ \\
        $\epsilon$ & Token-$Y$ mismatch between $T_F$ and $T_B$   & \textbf{HS2} & $10\%$ \\
        \midrule
        $n_{\min}$                       & Sandwiches per entity          & \textbf{HA2} & $100$  \\
        $w_{\min}$                       & Profitable sandwich percentage      & \textbf{HA2} & $0.85$ \\
        $\overline{\mathsf{SC}}_{\min}$  & Mean victim slippage consumed  & \textbf{HA3} & $0.90$ \\
        $\widetilde{\mathsf{FG}}_{\max}$ & Median frontrun--victim gap    & \textbf{HA3} & $75$   \\
        \bottomrule
    \end{tabularx}
\end{table}

Following the workflow in \cref{fig:our_workflow}, we implement our detection framework, collect data, and build the sandwich and attacker datasets on an Ubuntu server with a 16-core Intel(R) Xeon(R) E-2388G @ 3.20GHz CPU, 64\,GB RAM, and 1\,TB SSD.

\subtitle{Parameter selection}
We summarize the parameter settings in \cref{tab:parameter_selection} and explain them below.
For sandwich-instance-level shape detection, we set the threshold of remaining token $Y$ after the frontrunning and backrunning transactions to $\epsilon := 10\%$ (consistent with~\cite{qin2022quantifying}, while \cite{torres2021frontrunner} uses $1\%$), and the intra-set position gap to $t := 100$ to accommodate reasonable multi-split sandwiches.
For attacker-level intent recognition, excluding bundle sandwich entities, we consider only entities with at least $n_{\min} := 100$ sandwich attacks as active intentional attackers.
The parameters $w_{\min}$, $\overline{\mathsf{SC}}_{\min}$, and $\widetilde{\mathsf{FG}}_{\max}$ are determined from our detection results.
We provide details of their selection and sensitivity analysis in \cref{app:parameter-selection}.

\begin{figure*}[!t]
    \centering
    \includegraphics[width=\linewidth]{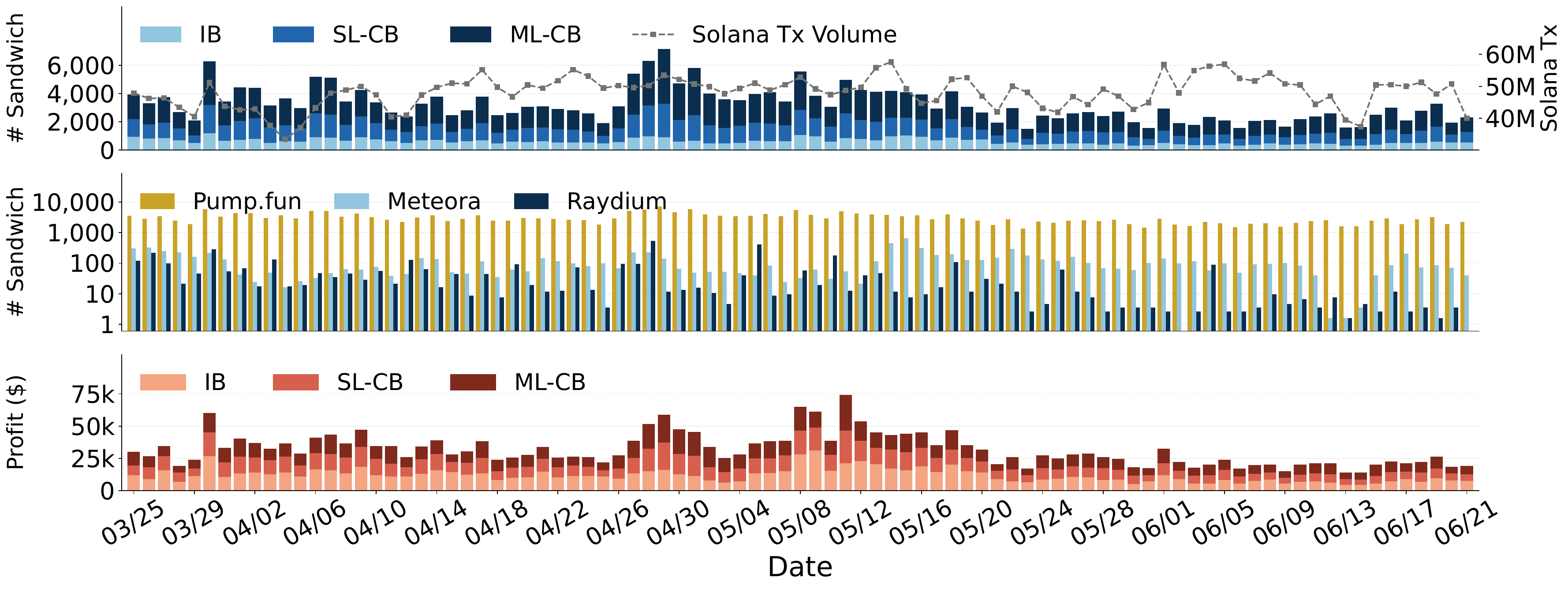}
    \caption{Daily sandwich attack activity over epochs 946--990. \textit{Top}: daily attack count and Solana transaction volume. \textit{Middle}: daily attack count by venue. \textit{Bottom}: daily profit. IB, SL-CB, and ML-CB denote in-block, single-leader cross-block (spanning blocks produced by the same leader), and multi-leader cross-block (spanning blocks produced by different leaders), respectively.}
    \label{fig:daily-sandwich}
\end{figure*}

\subtitle{Building dataset}
We apply our detection framework over a 45-epoch (90-day) window covering Solana epochs 946--990.

The sandwich-instance-level shape detection (\textbf{HS1--HS3}) scans a total of $19$ million blocks containing $23.6$ billion transactions and identifies $24.5$ million shape-like ``sandwich instances''.
However, this raw output is highly noisy; for example, only $47.4\%$ of the detected instances are profitable (i.e., $\dx_B - \dx_F > 0$).
This result confirms our observation that the first phase alone introduces a substantial number of false positives and overestimates sandwich activity on Solana, therefore requiring further refinement.

The attacker-level intent recognition then attributes the identified ``sandwich instances'' to $763{,}403$ entities.
With \textbf{HA1}, we find that $152$ entities execute at least one bundle sandwich.
For the remaining entities, only $177$ simultaneously pass \textbf{HA2} and \textbf{HA3}:
during this step, only $584$ entities ($0.07\%$) pass the economic gate \textbf{HA2}, indicating that very few high-frequency actors can achieve sustained profitability;
the capability gate \textbf{HA3} further filters out $407$ entities.
Overall, the second phase obtains an intentional sandwich attacker set containing $329$ attackers with $288{,}710$ sandwiches.

\subtitle{Validating dataset}
We conduct the following experiments to validate the above results: 
(1) manual analysis to verify that the identified sandwich instances, particularly those involving different sandwich variants, conform to our definitions and are correctly detected; 
(2) manual analysis to verify that the identified sandwich attackers are not misreported; 
(3) comparison with \textit{Sandwiched.me}~\cite{Sandwichme}, which, to our knowledge, is the only existing source for detecting sandwich attacks on Solana, to further validate our results.
We detail the criteria and procedures for the manual analysis in \cref{app:validate-dataset}.

For the first experiment, three authors randomly select 1,000 samples from the captured sandwich instances for manual analysis. 
Specifically, we collect $300$, $600$, $50$, and $50$ instances for textbook, cross-block, multi-split, and signer-changing sandwiches, respectively, following their relative prevalence in the detected dataset.
The analysis requires approximately 30 human hours. 
We confirm that all $1{,}000$ samples conform to the definitions of their corresponding variants and are correctly detected by \textbf{HS1--HS3}, demonstrating the correctness of our instance-level shape detection.

In the second experiment, three authors independently inspect all $177$ attackers identified by \textbf{HA2--HA3}, along with their sandwiches and complete Solana activity histories, to determine whether they are genuine sandwich attackers.
When conflicts arise, they discuss and reconcile the results with a fourth author to resolve disagreements and reduce human subjectivity.
The analysis requires approximately 54 human hours.
The experiment confirms that $170$ ($96\%$) of the $177$ entities are genuine sandwich attackers and identifies $7$ misreported entities, all of which are token launch \textit{sniper bots}~\cite{reddit2024sniperbot} on Pump.fun rather than sandwich attackers.

In the third experiment, we compare our results with the report from \textit{Sandwiched.me} over epoch 946.
\textit{Sandwiched.me} only includes profitable textbook sandwiches, and we collect $2{,}069$ cases from its stream, among which $1{,}988$ ($96.1\%$) are captured by our instance-level shape detection.
Meanwhile, after intent recognition, attackers in our dataset execute $1{,}641$ such sandwiches over epoch 946, among which $1{,}544$ overlap with \textit{Sandwiched.me}.
We inspect the remaining $444$ instances and find that they are excluded because their actors fail \textbf{HA2}, due to insufficient attack frequency or inability to maintain a stable win rate over time.
These results demonstrate two points: first, our instance-level shape detection achieves high recall compared with \textit{Sandwiched.me}; second, attacker-level intent recognition is necessary to effectively filter out coincidental entities that cannot sustain sandwich attacks.

Excluding the $7$ misreported entities identified in the second experiment, our final sandwich and attacker dataset from the three-month window contains $322$ attackers with $286{,}219$ sandwiches, serving as the basis for measurement in \cref{sec:measure-sandwich}.

\section{Measuring Sandwich Attacks} \label{sec:measure-sandwich}
This section presents a measurement of sandwich attacks and attackers on Solana over a three-month period, characterizing them from multiple perspectives, including volume, profitability, venues, Jito bundle usage, and prevalence of sandwich variants.
Additional analyses of attack costs, profit breakdowns, and involved on-chain programs are provided in \cref{app:statistic}.

\subsection{Volume, Profitability and Venues}

For each attack involving the token pair $(X, Y)$, we compute the sandwich profit as $\dx_B \cdot \frac{\dy_F}{\dy_B} - \dx_F$, which simplifies to $\dx_B - \dx_F$ when $\dy_F = \dy_B$.
To express profits in USD, we use price data for the top 200 most frequently traded tokens used as token $X$.
Overall, during the measurement window, detected attacks extract an estimated $34{,}603$~\$SOL in profit (approximately $\$2.8$M) from $225{,}513$ victim users.
\cref{fig:daily-sandwich} shows daily sandwich volume and profit alongside Solana transaction volume. Daily sandwich volume and profit closely follow user transaction volume, suggesting that attacks increase during heightened on-chain activity, as higher transaction volume creates more exploitation opportunities.

\begin{figure}[!t]
    \centering
    \includegraphics[width=\linewidth]{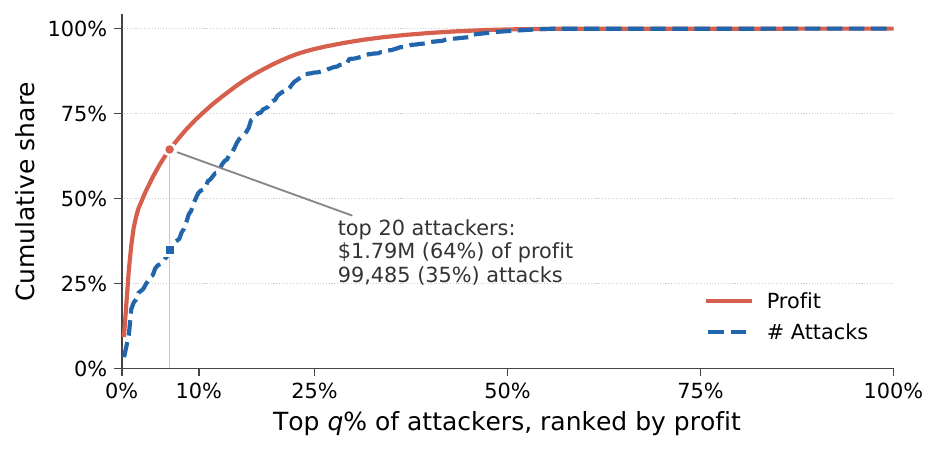}
    \caption{Profit concentration across attackers, ranked by profit. The top $1\%$ (4 attackers) capture $36\%$ of the profit, the top $10\%$ capture $75\%$, and the top $25\%$ capture $94\%$.}
    \label{fig:profit-concentration}
\end{figure}

Profit is far from evenly distributed across attackers, as top attackers capture most of the profit through a large number of sandwich attacks. \cref{fig:profit-concentration} shows that the top 20 attackers (approximately the top $6\%$) by profit account for around $64\%$ of the total profit while executing $35\%$ of all attacks. We provide their statistics in \cref{app:address} for reference.

All attacks occur on three Solana DEXes: Pump.fun, Meteora, and Raydium. As shown in \cref{fig:daily-sandwich}, among them, Pump.fun is the predominant target, accounting for $95.2\%$ of all attacks.
Pump.fun pools typically involve newly issued, low-liquidity tokens, whose prices are sensitive to individual trades and therefore more susceptible to exploitable price impacts.
In these attacks, \$SOL is the dominant counter-asset (i.e., token $X$), appearing in $92.2\%$ of all sandwiches.

\textit{Takeaway}: Sandwich attacks on Solana are highly profitable, scale with overall on-chain activity, and are largely concentrated in volatile, low-liquidity DEX pools. Profit is also highly concentrated among top attackers.

\subsection{Bundle Sandwiches Are Becoming Rare} \label{sec:bundle-usage}

Prior work~\cite{gerzon2025jitomev} reported that bundle sandwiches were prevalent in early 2025.
However, this trend has changed: in our dataset, bundle sandwiches account for only a small fraction of all sandwich attacks.
During the three-month measurement period, we capture only $480$ bundle sandwiches ($0.17\%$ of all), yielding $\$6.0$K in total profit from $152$ attackers.
The average bundle sandwich yields $0.16$ \$SOL.

These cases are highly concentrated: the top three attackers alone account for $59\%$ of bundle sandwiches, with $200$, $49$, and $34$ instances, respectively.
The remaining attackers are mostly one-shot users: $135$ of the $152$ attackers ($89\%$) execute a single bundle sandwich, and $95\%$ execute at most three.
Such accounts appear to be used once and discarded, suggesting address rotation to avoid attention.
The most profitable bundle sandwich attacker, \attacker{2YMM3}, executes $34$ bundle sandwiches and earns $23.7$~\$SOL ($\$1.9$K) from them, achieving a $100\%$ win rate.
We also observe that \attacker{2YMM3} executes both bundle and non-bundle sandwiches, indicating that effective attackers combine multiple execution strategies.

One explanation for the reduced use of bundle sandwiches is Jito's \texttt{dontfront} feature~\cite{jitoDontFront}, which causes the Jito block engine to reject any bundle placing another (adversarial) transaction before one containing the \texttt{jitodontfront} parameter.
Consistent with this explanation, none of the detected bundle sandwich victims contains the \texttt{jitodontfront} parameter, suggesting that the \texttt{dontfront} feature effectively constrains bundle sandwiches involving protected transactions.

Nevertheless, we note Jito's \texttt{dontfront} feature is bundle-scoped and does not protect users against non-bundle sandwiches: we identify $58{,}932$ victim transactions containing the \texttt{jitodontfront} parameter that remain vulnerable outside Jito bundles. These victims are involved in $46{,}145$ non-bundle sandwich attacks, resulting in $\$335$K of exploited profit.

\textit{Takeaway}: Bundle sandwiches are becoming rare during our measurement window, and the \texttt{dontfront} feature mitigates only bundle-scoped frontrunning, leaving non-bundle sandwich attacks still unaddressed.

\subsection{Prevalence of Cross-block Extensions}

\begin{figure}[!t]
    \centering
    \includegraphics[width=\linewidth]{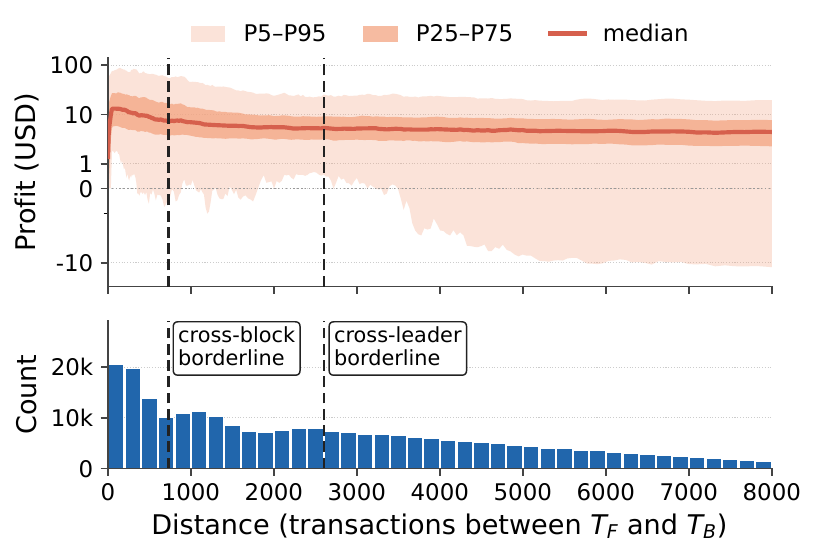}
    \caption{Sandwich distance versus profit. \textit{Top}: profit percentiles by distance. \textit{Bottom}: number of sandwiches by distance. The two dashed lines indicate the average distances at which sandwiches cross a block or a leader boundary.}
    \label{fig:dist-profit}
\end{figure}

\begin{table}[!t]
    \caption{IB, SL-CB, and ML-CB sandwich statistics for the top 20 attackers. \emph{Avg.} denotes the mean profit per sandwich, and \emph{WR} denotes the share of attacks that close with a profit.}
    \label{tab:geometry-econ}
    \centering
    \setlength{\tabcolsep}{6pt}
    \resizebox{\linewidth}{!}{ \begin{tabular}{l r r r r}
    \toprule
        & \textbf{\# Sandwich} & \textbf{Profit (\$)} & \textbf{Avg.\ (\$)} & \textbf{WR} \\
        \midrule
        IB    & 35,654 ($35.8\%$) & 882,433 ($49.3\%$) & 24.97 & $93.9\%$ \\
        SL-CB & 33,230 ($33.4\%$) & 528,650 ($29.5\%$) & 16.60 & $90.5\%$ \\
        ML-CB & 30,601 ($30.8\%$) & 378,904 ($21.2\%$) & 13.08 & $88.5\%$ \\
        \bottomrule
    \end{tabular}
    }
\end{table}

Our measurement reveals that cross-block sandwiches are common on Solana but less profitable than in-block sandwiches.
\cref{fig:daily-sandwich} shows their prevalence: among the $286$K sandwiches, $19.0\%$ are in-block (IB), $31.5\%$ are single-leader cross-block (SL-CB), and $49.5\%$ are multi-leader cross-block (ML-CB).
However, IB sandwiches generate higher total profit, earning $\$1{,}043{,}304$ ($37.6\%$), compared with $\$853{,}649$ ($30.7\%$) and $\$880{,}409$ ($31.7\%$) for SL-CB and ML-CB sandwiches, respectively.

We define the \emph{distance} of a sandwich as the number of transactions between $T_F$ and $T_B$.
\cref{fig:dist-profit} shows that profitability decreases as distance increases.
Although longer distances may include more victims, they also expose attackers to more counteracting swaps that move pool prices against them: $65.2\%$ of IB sandwiches encounter no such swaps, compared with $25.1\%$ of SL-CB and $12.5\%$ of ML-CB sandwiches.

\subtitle{Causes of cross-block sandwiches}
To understand the causes of cross-block sandwiches, we analyze the top 20 attackers, which represent the most profitable strategies, in \cref{tab:geometry-econ}.
For these attackers, ML-CB and SL-CB sandwiches remain prevalent, although their shares decrease compared with all attackers, while IB sandwiches remain the largest profit source.

\begin{figure}[!t]
    \centering
    \includegraphics[width=0.75\linewidth]{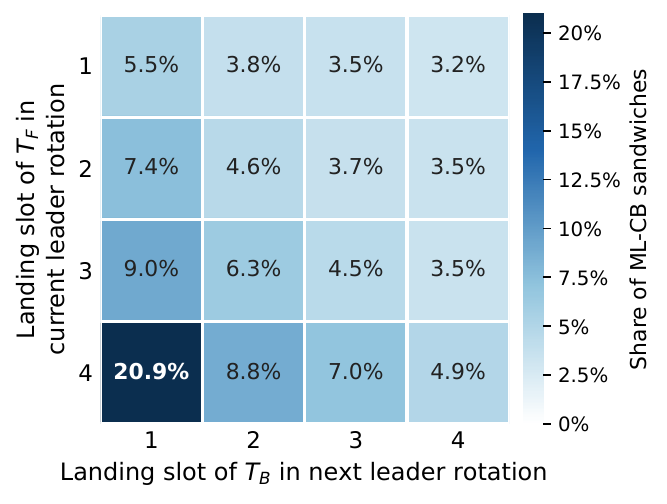}
    \caption{Distribution of where $T_F$ and $T_B$ of ML-CB sandwiches land within two adjacent leader rotations, based on the $30{,}601$ ML-CB sandwiches executed by the top $20$ attackers.}
    \label{fig:rotation-heatmap}
\end{figure}

Cross-block sandwiches hence do not appear to be an independent profit-maximizing strategy for high-efficacy attackers; instead, they arise when attackers cannot fully control transaction ordering due to Solana's block structure and network competition.
After submitting $T_F$, an attacker cannot always include $T_B$ in the same slot. Since a Solana leader produces four consecutive slots, $T_B$ may land in a later slot of the same leader, forming SL-CB sandwiches. If $T_F$ occurs near the end of a leader's slot range, $T_B$ may instead land in a slot produced by the next leader, forming ML-CB sandwiches.
As evidence, \cref{fig:rotation-heatmap} shows that ML-CB sandwiches most commonly place $T_F$ in the fourth slot of one leader and $T_B$ in the first slot of the next leader.

\textit{Takeaway}: Cross-block sandwiches are more common than in-block sandwiches on Solana, but longer distances increase exposure to intervening swaps and reduce profitability. High-efficacy attackers still rely primarily on in-block sandwiches for profit. Cross-block sandwiches mainly arise from delayed backrunning rather than intentional strategy changes.

\subsection{Prevalence of Structural Extensions} \label{sec:measure_evasive}

We next quantify the prevalence of structural sandwich variants, i.e., multi-split and signer-changing sandwiches.

\subtitle{Multi-split}
We identify only one attacker that specializes in multi-split sandwiches: \attacker{hnu69} executes $116$ multi-split sandwiches and earns $195$~\$SOL ($\$15{,}622$). This attacker is highly profitable, achieving a $99.1\%$ win rate and an average profit of $1.68$~\$SOL per sandwich.

One notable characteristic is that all $116$ cases follow the multi-backrun pattern rather than the multi-frontrun pattern.
This may be because the frontrunning transaction must be placed immediately before the victim to influence its execution price, whereas the backrunning leg has a looser timing constraint and can therefore be split more easily.

The attack pattern is highly consistent: $69\%$ of its sandwiches contain $4$ backrunning transactions, suggesting an intentional strategy rather than accidental transaction splitting.
Specifically, its $T_F$ is placed within $10$ positions of the victim transactions in $60\%$ of attacks ($\widetilde{\mathsf{FG}}_e = 8$), with an average of $7$ victims per sandwich.
The first backrunning transaction $T_{B,1}$ typically appears $200$ positions after the victim transactions and partially closes the position, followed by other $T_{B,i}$ transactions within the next $50$ positions in $90\%$ of cases to close the remaining position. One such example is shown in \cite{SolanaSandwichExampleMultiSplit}.

These observations suggest two possible motivations for multi-split sandwiches.
First, multi-splitting may be an optimized strategy in which the attacker deliberately splits the backrunning leg to capture more victims.
Second, the attacker may use transaction splitting to evade sandwich detection.

\subtitle{Signer-changing}
We identify two attackers, \attacker{F4qeu} and \attacker{Bm3k3}, that adopt the first signer-changing strategy in \cref{sec:sandwich-variants}: $T_F$ and $T_B$ are sent by different signers, while the token accounts they trade through share the same owner. Together, they execute $5{,}858$ sandwiches and earn $1{,}836$~\$SOL.

\attacker{F4qeu}, paired with \attacker{6LL3f}, is the fifth most profitable attacker in our dataset, consistently executing $5{,}441$ such attacks over the three-month measurement period and earning $1{,}787$~\$SOL ($\$142{,}989$).
In every attack, $T_F$ is signed by \attacker{6LL3f}, while $T_B$ is signed by \attacker{F4qeu} and sells exactly the amount of tokens purchased by $T_F$.
\cite{SolanaSandwichExampleChangeSigner1} provides one example, in which \attacker{6LL3f} buys $299{,}757{,}447$ units of a Pump.fun token for $13.81$~\$SOL, four victims subsequently buy the same token, and \attacker{F4qeu} sells the identical amount for $28.08$~\$SOL.

By contrast, we do not identify any attacker that uses additional transfer transactions to change signers.
One possible explanation is that these extra transfers increase execution complexity, making the strategy difficult to deploy at scale.

\textit{Takeaway}: Structural extensions of sandwiches do exist on Solana, but at a limited scale, with only a handful of strategic and profitable attackers specializing in them. They share two characteristics: high per-attack profit and greater stealth.

\section{Sandwich Attackers Associating Validators}\label{sec:attacker-and-validator}

This section presents two possible mechanisms through which sandwich attackers associate with validators to execute sandwich attacks efficiently.
We provide a method to link attackers and validators in our dataset, revealing observed patterns consistent with these mechanisms.
For reference, the associated attacker and validator addresses are reported in \cref{app:address}.

\subsection{Two Possible Mechanisms} \label{sec:collude-mechanism}

\begin{figure}[!t]
    \centering
    \includegraphics[width=\linewidth]{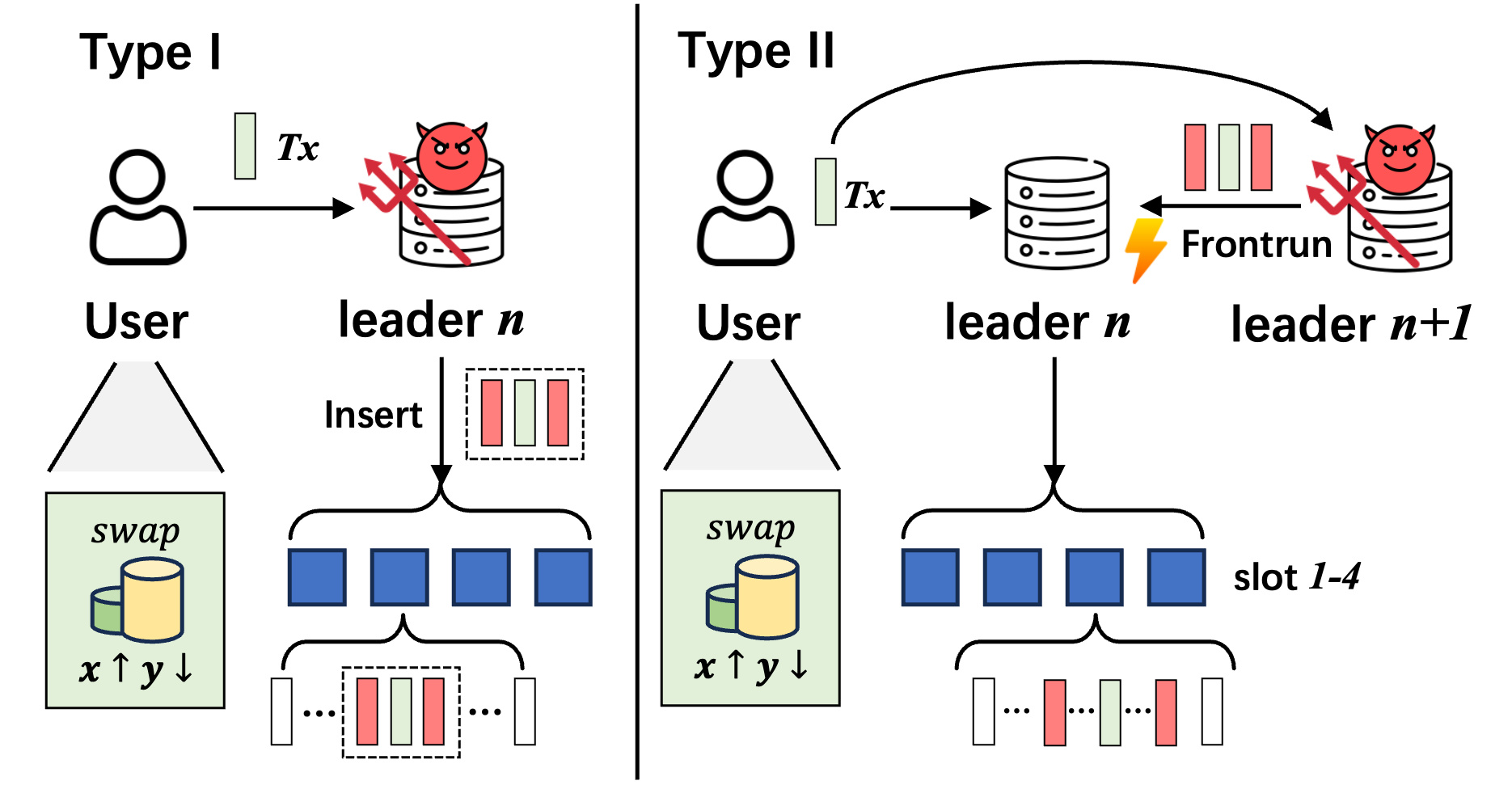}
    \caption{Illustration of two mechanisms through which sandwich attackers associate with validators to execute attacks.}
    \label{fig:validator_sandwich}
\end{figure}

Below, we present two mechanisms through which sandwich attackers can associate with Solana validators or directly operate validator nodes, exploiting validators' transaction visibility and ordering advantages to execute attacks efficiently.
Such practices are particularly harmful to the ecosystem.
For clarity, \cref{fig:validator_sandwich} illustrates both mechanisms.

\subtitle{Type I: leader insertion}
A Solana leader has both capabilities required for a sandwich attack: it receives user transactions routed to it and determines their ordering.
During a validator's leader rotation, an associated attacker can leverage the validator to inspect incoming transactions and directly insert adversarial transactions ($T_F, T_B$) around a victim transaction $T_V$ as the block is built.
This form of association has two main observable characteristics.
First, the attacker's sandwiches are expected to be highly concentrated within the leader rotations of a specific validator.
Second, direct insertion avoids auction or bundle competition, so $T_F$ and $T_B$ are expected to incur relatively low transaction fees.
Moreover, because the validator directly controls ordering, it can place $T_F$ and $T_B$ close to $T_V$ to minimize interference from other transactions, even without a Jito bundle.

\subtitle{Type II: downstream-leader frontrun}
The current leader is not the only node that may observe pending transactions on Solana. For example, for fault tolerance, RPC nodes and validators may forward transactions not only to the current leader but also to upcoming leaders.
An upcoming leader may therefore observe a pending victim $T_V$ before execution.
Then, an attacker can leverage such a validator to access user transactions, construct $T_F$, and race it to the current leader to frontrun $T_V$, either by paying a priority fee or by using a privileged validator-to-validator forwarding path~\cite{SWQoS}.
After $T_F$ and $T_V$ are submitted, the attacker forwards $T_B$ to close the position.
Unlike \textbf{Type I}, these sandwiches need not be concentrated within the associated validator's leader rotations and may instead appear in nearby rotations, making them harder to detect.
Moreover, because the validator does not directly control ordering, the attacker's $T_F$ and $T_B$ are expected to be farther from $T_V$.

\subsection{Spotting Attacker--validator Association}

We propose a methodology to identify whether an attacker's sandwiches are abnormally concentrated around a specific validator's leader rotations, providing evidence of the potential associations described above.

Let $\mathcal{S}_a$ denote the set of sandwiches executed by attacker $a$, with $|\mathcal{S}_a|$ its size.
For each sandwich $\mathcal{S} \in \mathcal{S}_a$, let $r$ denote the leader rotation containing $\mathcal{S}$.
We define a $\pm k$ window around $r$ as
$\mathcal{W}(r) \assign \{r+\delta : -k \le \delta \le k\}$,
covering the rotation containing the sandwich and its $\pm k$ neighboring rotations, whose leaders may also have visibility into the relevant transactions.

Let $N$ denote the total number of leader rotations over epochs 946--990.
For each validator--attacker pair $(v,a)$, let $N_v$ denote the number of rotations assigned to validator $v$, and let $N_{a,v}$ denote the number of times $v$ appears as the leader of a rotation in $\mathcal{W}(r)$ across all $\mathcal{S} \in \mathcal{S}_a$.
If $a$'s sandwiches were randomly distributed across leader rotations, then $N_{a,v}/|\mathcal{S}_a|$ would be close to $(2k+1)N_v/N$.
We therefore define the \emph{enrichment ratio} of $a$ with respect to $v$ as
\begin{equation}
  \eta_{a,v} \assign \frac{N_{a,v} \cdot N}{(2k+1)\cdot N_v \cdot |\mathcal{S}_a|},
  \label{eq:enrichment}
\end{equation}
where $\eta_{a,v}\approx 1$ indicates little association, while $\eta_{a,v}\gg 1$ means that $a$'s sandwiches appear near $v$ far more often than expected, suggesting a strong attacker--validator association.
In practice, we set $k=2$, assuming that an attacker's sandwiches may appear within $\pm2$ leader rotations of its associated validator's rotation.

\subsection{Identifying Associations in Our Dataset}

For each $(a,v)$ pair, we require $N_{a,v} \geq 100$ to avoid coincidental associations.
Applying the methodology to our dataset, we identify 12 attackers with $\eta_{a,v} \geq 10$ for at least one validator, indicating strong attacker--validator associations.
Further analysis groups these attackers by their associated validators into three teams, whose behaviors match the mechanisms described in \cref{sec:collude-mechanism}.
We note that the identified associations reflect anomalous attacker behavior consistent with the mechanisms, but do not directly provide evidence of misconduct or collusion by the validators.
For example, the attackers' access to user transactions could also result from unintended transaction leakage.

\subtitle{Team 1}
Attackers \attacker{KKKzQ} and \attacker{HwGqF} achieve the highest enrichment ratios in our dataset and are both strongly associated with the same validator, \validator{BfgMd} ($\eta_{a,v} \approx 357$). Their sandwich statistics closely match the \textbf{Type I} attacking mechanism.

\attacker{KKKzQ} and \attacker{HwGqF} execute $2{,}560$ sandwiches in total ($2{,}038$ and $522$, respectively), earning a combined profit of $50$~\$SOL ($11$ and $39$~\$SOL, respectively).
Despite the profit difference, they exhibit highly similar behavioral profiles, with win rates and average slippage consumption close to $100\%$, suggesting consistent visibility into victim transactions.
Consistent with mechanism \textbf{Type I}, \emph{every} sandwich from these two attackers lands exactly in a slot led by validator \validator{BfgMd} ($\delta=0$).
Moreover, both attackers have $\widetilde{\mathsf{FG}}=1$, indicating that $T_F$ almost always immediately precedes $T_V$.
Such tight ordering is highly unlikely without privileged control over transaction ordering.

This evidence suggests that \attacker{KKKzQ} and \attacker{HwGqF} exhibit behavior consistent with access to \validator{BfgMd}'s leader-period transaction visibility and ordering advantages.

\begin{figure}[!t]
    \centering
    \includegraphics[width=\linewidth]{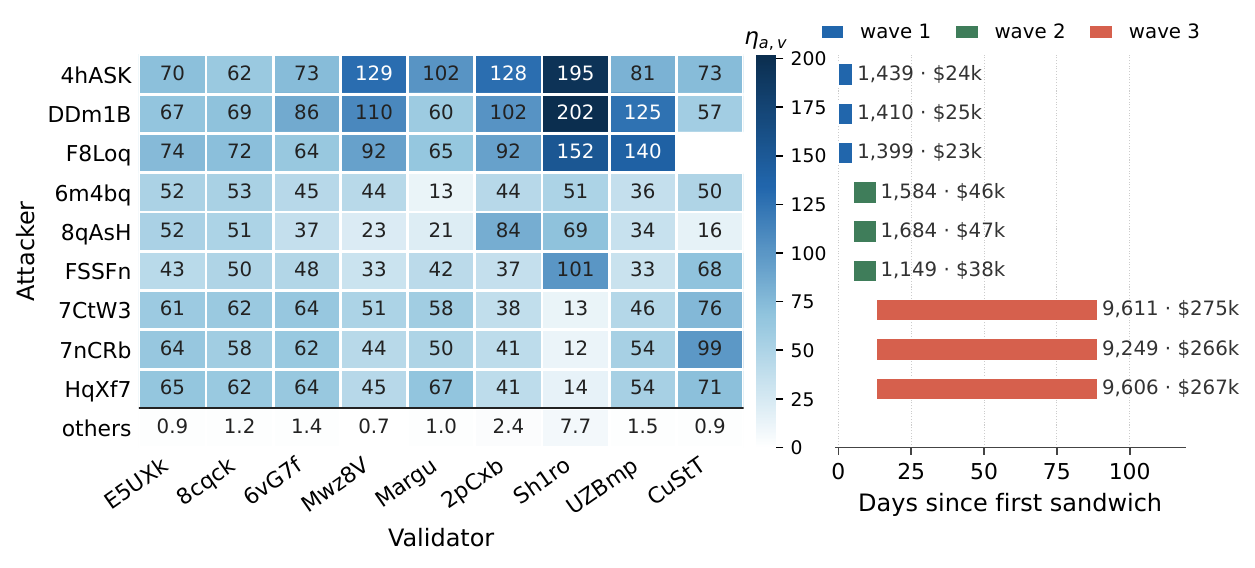}
    \caption{\textit{Left}: pairwise $\eta_{a,v}$ for the $9$ attackers sharing the same set of $9$ validators in Team~2; the bottom row reports the average value for each validator as a reference. \textit{Right}: each attacker's active span during the measurement window, showing three waves that launch attacks sequentially.}
    \label{fig:7_1_cohort_heatmap}
\end{figure}

\subtitle{Team 2}
A group of $9$ attackers exhibit high enrichment ratios with the same set of $9$ validators (\cref{fig:7_1_cohort_heatmap}), and their statistics closely match the \textbf{Type II} mechanism.
This team executes $37{,}131$ sandwiches and earns $12$K~\$SOL ($\sim\$1$M), accounting for approximately $36\%$ of the total profit in our dataset.
Notably, \attacker{7CtW3}, \attacker{HqXf7}, and \attacker{7nCRb} are the three most profitable attackers in our dataset.
They achieve a win rate of approximately $90\%$, $\overline{\mathsf{SC}} \approx 0.97$, and $\widetilde{\mathsf{FG}} = 31$ positions, with only $33.3\%$ of their sandwiches crossing blocks.

The team exhibits three additional properties:
(i) \textit{Peak offset at $\delta=+1$.} Unlike Team~1 ($\delta=0$), the $9$ validators most frequently lead the rotation immediately following the one containing these attackers' sandwiches ($\delta=+1$). They lead at $\delta=+1$ in $7{,}510$ cases ($22\%$), at $\delta=+2$ in $12\%$, and at $\delta=-1$ in $6\%$, while almost none lands in their own rotations.
A permutation test in \cref{app:permutation} rejects coincidence.
(ii) \textit{Higher priority fee.} As detailed in \cref{app:attacker-comparison}, unlike Team~1 attackers that pay only the network base fee, Team~2 attackers pay higher priority fees. This suggests that they do not rely on direct ordering control, but instead combine priority fees with associated validators' advantages in transaction forwarding to obtain favorable ordering.
(iii) \textit{Address rotation.} The $9$ attackers divide into three waves ($T_1$, $T_2$, and $T_3$), each containing three attackers with similar attack counts, profits, and behaviors.
Their active periods do not overlap: by examining account histories, we find that attackers in $T_i$ operate for a period, transfer profits to attackers in $T_{i+1}$, and then cease operation as $T_{i+1}$ becomes active, indicating clear address rotation.
\cref{fig:7_1_cohort_heatmap} illustrates their active periods.

Together, this evidence suggests that Team~2's behavior is most consistent with the \textbf{Type II} mechanism: attackers leverage validators' leader privileges to observe user transactions and frontrun victims for profit.
The peak at $\delta=+1$ suggests that these validators obtain most victim transactions when they are the next scheduled leader.
Meanwhile, address rotation may help obscure traces of this highly effective sandwich execution mechanism.

Team~3 consists of the high-efficacy attacker \attacker{F4qeu}, which specializes in the signer-changing sandwiches described in \cref{sec:measure_evasive}.
Its behavior is also most consistent with the \textbf{Type II} mechanism and is strongly associated with $6$ validators.
We provide its detailed profile in \cref{app:attacker-team-3}.

\section{Discussion and Limitation}

\subsection{Other Attack Mechanics} \label{sec:other-mechanics}

Although validator-associated sandwich attacks are the most profitable on Solana, as discussed in \cref{sec:attacker-and-validator}, other mechanisms may also exist.
Such mechanisms must address both transaction ordering and visibility.

Bundle execution provides direct ordering control, but bundle sandwiches have become increasingly rare due to community mitigation efforts.
Beyond bundles, priority-fee racing remains a practical approach.
For example, the fourth most profitable attacker, \attacker{E45YL}, executes $21{,}622$ sandwiches and earns $\$197{,}152$, with a $98.2\%$ win rate.
As shown in \cref{app:attacker-profile}, it achieves lower average profit while paying higher priority fees than validator-associated attackers.
Its mean frontrunning fee is $700\times$ Solana's base network fee ($5 \times 10^{-6}$~\$SOL), approximately $4.4\times$ its backrunning fee.
This asymmetry reflects its strategy: paying more to place $T_F$ before the victim while keeping $T_B$ cheaper.
Moreover, $74.4\%$ of \attacker{E45YL}'s sandwiches are cross-block, suggesting weaker ordering control.

How attackers obtain early transaction visibility is harder to infer from on-chain data.
Potential sources include RPC nodes, private routing channels, DeFi application interfaces, and access to other validators.
Future work could investigate these off-chain channels to better understand how attackers observe victim transactions before execution.

\subsection{Solana Sandwich as a Moving Target} \label{sec:moving-target}
Our three-month measurement analyzes the characteristics of the Solana sandwich ecosystem in one recent snapshot,
while its full history is beyond our scope.
The ecosystem evolves rapidly, which makes it a moving target for empirical measurement and introduces several limitations.

During our measurement period, sandwich volume tracked the market, while the composition, profitability, and venues of the attacks remained stable. However, the ecosystem is not static and can evolve quickly.
For example, during our study, we observed that Jito bundles no longer dominated sandwich execution, in contrast to the recent study~\cite{gerzon2025jitomev}, where bundle sandwiches were prevalent.
Highly effective attackers may migrate to new addresses or modify their strategies to reduce attribution and evade detection.
Protocol changes could also alter these patterns.
Therefore, our results and methodology should be applied to other periods with caution.

Our detection methodology also has several limitations.
First, attackers may frequently rotate addresses or use one-time addresses to evade detection, while our framework focuses on active attackers with repeated activity ($n_e \geq n_{\min}=100$ in our setting).
Second, our cross-block detection relies on a finite ordering window and may miss sandwiches spanning wider ranges (e.g., across three or more leaders), although such cases are likely rare due to the required timing coordination.
Third, our signer-linking logic captures address changes connected through direct transfers but does not track more complex multi-hop transfers.
Given these limitations, our measurements should be interpreted as a lower bound for the observation period.
Future work could address these limitations by developing more comprehensive attacker-tracking techniques based on the dataset established in this work.

Finally, our methodology partially depends on features of Solana's design, such as its transaction routing, deterministic leader schedule, and assignment of consecutive slots to the same leader. Parts of our methodology may apply to systems that share some of these features. For example, Monad also forwards pending transactions to upcoming leaders~\cite{monadDocs}, and BNB Smart Chain gives each scheduled validator priority to produce several consecutive blocks~\cite{bep341}. On Base, an Ethereum L2, a designated sequencer orders transactions into blocks~\cite{baseDocs}.
However, we have evaluated our methodology only on Solana, and its applicability to other systems remains to be tested.

\subsection{Toward Multi-layer Sandwich Mitigation} \label{sec:sandwich-mitigation}

Many studies have explored how to mitigate negative MEV, including sandwich attacks.
Yang et al.~\cite{yang2024sok} provide a survey of existing countermeasures.
At the transaction-ordering layer, strong notions of \textit{fair ordering} are subject to impossibility results~\cite{kelkar2020order}. This has motivated two broad lines of research: protocols that relax the fairness requirement and instead target weaker notions of order fairness~\cite{kelkar2023themis}, and encrypted mempools that rely on ``commit-then-decrypt'' cryptographic techniques to constrain transaction ordering~\cite{bormet2025beat,bormet2025beast,choudhuri2024mempool,choudhuri2025practical}. Despite their conceptual appeal, many of these approaches remain challenging to deploy on high-throughput blockchains.

Solana has also introduced ecosystem-level defenses, but their protection remains incomplete. As shown in our bundle-usage analysis (\cref{sec:bundle-usage}), Jito's \texttt{dontfront} feature~\cite{jitoDontFront} can prevent sandwich attacks executed through Jito bundles, but does not protect against non-bundle sandwiches. Jito's proposed Block Assembly Marketplace (BAM)~\cite{HeliusBAM} uses TEEs~\cite{costan2016intel} to support deterministic block assembly, but cannot eliminate all validator-side transaction visibility or ordering advantages. Similarly, Solana's proposed Multi-Concurrent Proposers mechanism~\cite{HeliusConstellation} may reduce the influence of any single proposer, but does not make sandwich attacks impossible.

Trader-side defenses face a different limitation. As discussed, a common mitigation is to set a tight slippage tolerance~\cite{heimbach2022eliminating}. However, this creates a usability--security tradeoff: a tolerance that is too low increases the likelihood of swap failures, whereas a tolerance that is too high leaves sufficient price movement for sandwich attackers to exploit, as shown by Zhou et al.~\cite{zhou2021high} and further supported by our measurements.

Our findings suggest that sandwich mitigation on Solana should be treated as a multi-layer problem.
At the ecosystem layer, wallets, RPC providers, and monitoring services could maintain risk scores for entities repeatedly associated with sandwich activity, including attacker addresses and validator-related ordering patterns.
At the infrastructure layer, users and service providers should treat transaction routing as part of the security surface, since RPC providers, forwarding channels, and validators can all affect who gains early visibility into a user's transaction and, consequently, who can exploit ordering advantages.
Finally, at the application layer, CPMM-based AMMs remain structurally vulnerable because their predictable price impact creates exploitable slippage, motivating alternative designs such as dynamic pricing, private liquidity, other sandwich-resistant execution mechanisms~\cite{HeliusPropAMM}, and program-level defenses~\cite{qin2023blockchain,zhang2024nyx,ma2025surviving}.

\section{Related Work}

We discuss the literature most relevant to detecting and measuring MEV on existing blockchains, while studies on MEV mitigation are discussed in \cref{sec:sandwich-mitigation}.
Daian et al.~\cite{daian2020flash} were the first to study frontrunning attacks in the blockchain domain and introduced the concept of MEV, showing that blockchain validators or miners can exploit transaction ordering to extract profits.
Zhou et al.~\cite{zhou2021high} later formally defined sandwich attacks and characterized their underlying mathematical principles.
Subsequent studies measured MEV on Ethereum and its L2s~\cite{torres2021frontrunner,qin2022quantifying,weintraub2022flash,li2023demystifying,ferreira2024rolling}.
Torres et al.~\cite{torres2021frontrunner} conducted the first large-scale measurement of frontrunning attacks on Ethereum, while Qin et al.~\cite{qin2022quantifying} quantified MEV and categorized it into arbitrage, sandwich attacks, and liquidations.
Although these studies do not focus exclusively on sandwich attacks, their detection heuristics have been widely adopted by subsequent work~\cite{weintraub2022flash,ferreira2024rolling}.
For example, Weintraub et al.~\cite{weintraub2022flash} measured MEV in Ethereum private mempools such as Flashbots~\cite{Flashbot}, while Torres et al.~\cite{ferreira2024rolling} extended MEV measurement to Ethereum rollups and identified cross-layer MEV.
A recent study of Ethereum L2s reports that sandwich attacks are rare in private mempools~\cite{gogol2026servesandwichmevattacks}, contrasting with our observation that such attacks remain widespread on Solana.

Solana's high performance has also motivated studies of its scalability and throughput~\cite{duffy2021can,pierro2022can}, as well as the security of program execution~\cite{smolka2023fuzz,zheng2025does}.
However, possibly because Solana's DeFi boom occurred later than Ethereum's~\cite{SolanaSaga}, academic research on MEV in Solana remains limited.
The only recent study~\cite{gerzon2025jitomev} analyzes sandwich attacks on Solana using existing heuristics, but covers only bundle sandwiches executed through Jito~\cite{Jito}.
In contrast, our work aims to comprehensively capture sandwich attacks across the entire Solana ecosystem.
Finally, \textit{Sandwiched.me}~\cite{Sandwichme} is the only industry project that detects and reports sandwich attacks on Solana, but it neither open-sources its detection methodology nor provides a detailed dataset of detected sandwich attacks.

\section{Conclusion}
This work presents the first systematic study of sandwich attacks on Solana.
We construct a high-confidence dataset using both structural and intent-level analysis.
Our measurements characterize the prevalence, behavior, and execution mechanisms of the Solana sandwich ecosystem in a recent three-month snapshot, with particular attention to attackers and their relationships with validators.
We show that sandwich attacks persist on Solana, a blockchain without a public mempool, re-emerging through alternative execution mechanisms.
Parts of our methodology may apply to blockchains that share Solana's relevant design features, and these findings may also inform MEV mitigation on such systems.

\appendix

\section*{Acknowledgments}\addcontentsline{toc}{section}{Acknowledgments}
This research was supported by the National Natural Science Foundation of China (No.~62472383), the Fundamental Research Funds for the Central Universities (No.~226-2025-00004), and the Open Research Fund of the State Key Laboratory of Blockchain and Data Security, Zhejiang University.

\section*{Ethical Considerations}\addcontentsline{toc}{section}{Ethical Considerations}

\subtitle{Data and methodology}
Our study relies exclusively on publicly available on-chain data from the Solana blockchain and public APIs. We do not collect or reveal personally identifiable information, private keys, or off-chain user data.

\subtitle{Naming on-chain entities (\cref{sec:attacker-and-validator})}
We name the attacker and validator addresses in our analysis. These are pseudonymous on-chain entities whose activity is publicly visible on the ledger; we perform no deanonymization and do not report operator names or hosting information.
The reported attacker--validator associations reflect observed attacker behavior. They are not evidence of misconduct, intent, or collusion by the validators or their operators, and they may also be consistent with unintended transaction leakage.
We name the addresses so that others can verify our results and so that users, infrastructure providers, and protocol designers can make informed decisions.

\subtitle{Responsible disclosure}
We disclosed our findings to stakeholders that can deploy defenses.
In August 2026, we shared the methodology, the dataset, and suggested mitigations with BlockRazor~\cite{blockrazorDocs}, a Solana RPC and transaction-acceleration provider. 
In September 2026, we shared the same material  with the Solana Foundation, which acknowledged our report and stated that it was aware of the issue.
To our knowledge, stakeholders are deploying and testing mitigations that align at a high level with the discussion in \cref{sec:sandwich-mitigation}; we do not disclose their details here.
We are open to sharing the same material with other stakeholders and to collaborating with them on further mitigations.

\subtitle{Net assessment}
We conclude that the net effect of this work is positive: it surfaces the channels through which sandwich attacks reach users and supports defenses such as those being deployed after our disclosure.

\section*{Open Science}\addcontentsline{toc}{section}{Open Science}

Our artifact includes all the code, data, and documentation needed to reproduce our analysis. It is permanently archived on Zenodo at \url{https://doi.org/10.5281/zenodo.24921491} and mirrored on GitHub at \url{https://github.com/LBruyne/solana-sandwich-avengers}.
All input data was collected from the Solana blockchain and the public APIs cited in the paper.

\begin{itemize}
\item \textit{Sandwich detector (Go).} The detector reads Solana blocks and identifies transaction sequences that match the sandwich patterns in \cref{sec:shape-detection}.
\item \textit{Sandwich intent analyzer (Python).} The analyzer applies the attacker-level criteria in \cref{sec:intent-detection} to distinguish intentional sandwich activity from coincidental matches.
\item \textit{Sandwich dataset.} The dataset covers epochs 946--990 and links each detected sandwich to its attacker identifier and the transactions analyzed in \cref{sec:measure-sandwich}.
\item \textit{Auxiliary data.} We include snapshots of token prices in USD from \textit{Moralis} and validator metadata from \textit{Stakewiz}. We also include the full leader schedule for the measurement period, which we use in \cref{sec:attacker-and-validator}.
\item \textit{Scripts.} The analysis and plotting scripts reproduce the paper's figures and tables from the artifact data.
\item \textit{Documentation.} The guide gives step-by-step instructions for repeating our data collection from raw Solana blocks.
\end{itemize}

\crefalias{section}{appendix}

\section{Sandwich Attack Mathematics} \label{app:sandwich-math}
This appendix derives the attacker's profit formula in the textbook sandwich attack (\cref{sec:background-3}) under the CPMM pricing rule of~\cref{sec:background-2}.
Pool fees are omitted throughout for brevity.

\subtitle{Setup}
Consider a CPMM pool with initial reserves $(x, y)$ and invariant $k = x \cdot y$.
The victim $T_V$ deposits $\dx_V$ of token~$X$; the attacker sandwiches $T_V$ with $T_F$ ($X \to Y$) just before and $T_B$ ($Y \to X$) after.

\subtitle{State transitions} The attack induces the following state transitions:
\begin{itemize}
    \item
    \textit{Frontrun $T_F$.} Depositing $\dx_F$ of $X$, the pool state becomes $(x+\dx_F,\, y-\dy_F)$, and by $(x+\dx_F)(y-\dy_F) = k$,
    \[
        \dy_F = \frac{y\cdot \dx_F}{x+\dx_F}.
    \]
    \item
    \textit{Victim $T_V$.} Starting from $(x+\dx_F,\, y-\dy_F)$ and depositing $\dx_V$,
    \[
        \dy_V = \frac{(y-\dy_F)\cdot \dx_V}{x+\dx_F+\dx_V} = \frac{xy\cdot \dx_V}{(x+\dx_F)(x+\dx_F+\dx_V)}.
    \]
    \item
    \textit{Backrun $T_B$ with $\dy_B = \dy_F$.} Selling $\dy_F$ of $Y$ back to the pool, the state becomes $(x+\dx_F+\dx_V-\dx_B,\, y-\dy_V)$, and by the invariant
    \[
        \dx_B = (x+\dx_F+\dx_V) - \frac{xy}{y-\dy_V}.
    \]
\end{itemize}

\subtitle{Profit}
Substituting $\dx_B$ into $\mathit{profit} = \dx_B - \dx_F$ gives
\begin{equation}
    \mathit{profit} = x + \dx_V - \frac{xy}{y-\dy_V}.
    \label{eq:sandwich-profit}
\end{equation}
Economically, the attacker buys $\dy_F$ of $Y$ at the pre-$T_V$ rate and sells the same $\dy_F$ back at the post-$T_V$ (higher) rate; the surplus is the share of $T_V$'s price impact that the attacker captures.

\subtitle{Impact on the victim}
Without $T_F$, the victim would have received $\dy_V^{\star} = y \cdot \dx_V / (x+\dx_V) > \dy_V$.
The shortfall $\dy_V^{\star} - \dy_V$ is the loss imposed on the victim, which (ignoring pool-side rounding) is exactly what $T_B$ extracts.

\subtitle{Slippage-bounded optimization}
The victim's slippage protection (\cref{sec:background-2}) requires $\dy_V \ge \dy_V^{\min}$ for some user-set bound $\dy_V^{\min}$, or equivalently a cap on $\dx_V$ for $Y \to X$ swaps; otherwise $T_V$ reverts and the sandwich fails.
Since $\partial \mathit{profit} / \partial \dx_F > 0$ on the feasible region, the optimal attacker strategy is to push $\dy_V$ down to $\dy_V^{\min}$ exactly, i.e.\ to saturate the slippage constraint.

In the idealized no-fee setting, this saturation admits a closed-form solution.
Substituting $\dy_V = \dy_V^{\min}$ into the expression of $\dy_V$ and letting $u = x + \dx_F$ yields the quadratic
\[
    u^2 + \dx_V \cdot u - \frac{xy \cdot \dx_V}{\dy_V^{\min}} = 0,
\]
whose positive root gives the optimal frontrun size
\begin{equation}
    \dx_F^{\star} = \frac{-\dx_V + \sqrt{\dx_V^2 + 4 x y \dx_V / \dy_V^{\min}}}{2} - x.
    \label{eq:optimal-frontrun}
\end{equation}

In practice, saturating this bound exactly is unattainable: the pool state may drift between $T_F$, $T_V$, and $T_B$ when other transactions are interleaved, pool fees distort the invariant, and on-chain integer arithmetic rounds every intermediate state.
Realistic attackers therefore resort to numerical search~\cite{zhou2021high} and settle for consuming nearly all the victim's slippage budget.
Nevertheless, the qualitative property, that an intentional attacker consumes the victim's slippage budget as tightly as possible, remains and grounds our \textit{slippage consumption} signal for intent classification.
 
\section{Details on Instance-level Detection} \label{app:algorithm}
This appendix provides the operational details of our implementation for instantiating \textbf{HS1--HS3} in shape-level sandwich detection (\cref{sec:shape-detection}) on Solana.
We first introduce a bucket-based optimization to accelerate detection, and then describe how the detection procedure is instantiated on Solana.

\subtitle{Bucket-based optimization}
For each candidate frontrunning transaction, a naive matching algorithm scans the remaining ordering window to identify the corresponding backrunning and victim sets, resulting in $O(n^2)$ complexity for a window containing $n$ swap transactions. Due to Solana's high throughput, a single block may contain approximately $n \approx 1{,}000$ transactions, while an ordering window can span several thousand transactions. At Solana's pace of 0.4~s per slot, directly applying such a detection algorithm incurs high computational overhead.

We make two observations that substantially reduce this cost.
First, \textbf{HS2} requires both adversarial legs to trade on the same pool in opposite directions, so a frontrunning transaction swapping $X \to Y$ in pool $p$ only needs to be matched against backrunning transactions swapping $Y \to X$ in the same pool.
Second, a Solana block typically contains swaps across a wide variety of pools and token pairs, meaning that only a small fraction of transactions in the window are relevant to any given frontrunning set.

We therefore can partition swap transactions in the window into \textit{buckets} keyed by $(p,A,B)$, where $p$ is the pool and $A$ and $B$ are the tokens gained and lost by the pool, respectively.
For a frontrunning transaction in bucket $(p,X,Y)$, matching backrunning transactions must lie in the \textit{reverse bucket} $(p,Y,X)$, while candidate victims lie in the same bucket $(p,X,Y)$.
Detection then operates within buckets with complexity $O\!\left(\sum_j n_j^2\right)$, where $n_j$ is the size of the $j$-th bucket.
With approximately balanced buckets ($n_j \approx n/m$), where $m$ is the number of buckets, this becomes $O(n^2/m)$.
Under Solana's long-tail pool distribution, where $m$ grows roughly linearly with $n$, the practical complexity approaches $O(n)$.

Below, we formally describe the shape-level detection.

\subtitle{Notation}
Given an \textit{ordering window} containing transactions $\txs$ and spanning $w \geq 1$ blocks, the procedure reports candidate triples $(T_F,T_V,T_B)$ that satisfy our operational instantiation of the generalized heuristics.
We write $\mathsf{sig}(T)$ for the signer set of transaction $T$ (which may be a set of addresses, since a Solana transaction may contain multiple signers) and $\mathsf{pos}(T)$ for its global position within $\txs$.

\subtitle{Preprocessing into buckets}
For each $T \in \txs$, the algorithm:
\begin{enumerate}[label=(\roman*),left=-0.1cm]
    \item skips $T$ if it failed or is a vote transaction;
    \item inspects $T$ to identify an AMM pool-level swap event at a pool account $p \notin \mathsf{sig}(T)$ whose balance shows a net gain of some token $A$ and a net loss of some token $B$, with amounts $\Delta_A^{\mathrm{in}}(T)>0$ and $\Delta_B^{\mathrm{out}}(T)>0$, and skips $T$ if no such event exists;
    \item assigns the swap event to bucket $\mathsf{bkt}=(p,A,B)$.
\end{enumerate}
Each bucket is sorted by $\mathsf{pos}$. Preprocessing runs in $\tilde{O}(|\txs|)$ time, leaving $n$ swap transactions across $m$ buckets.

\subtitle{Detection}
Fix a bucket $\mathsf{bkt}_j=(p,X,Y)$ and its reverse bucket $\mathsf{rev\_bkt}=(p,Y,X)$.
Let $O_Y^{+}(T)$ denote the set of owners whose token-$Y$ balance increases in transaction $T$, and $O_Y^{-}(T)$ the set of owners whose token-$Y$ balance decreases.
For a transaction set $S$, define
$\mathsf{sig}(S):=\bigcup_{T\in S}\mathsf{sig}(T)$
and
$O_Y^{\pm}(S):=\bigcup_{T\in S}O_Y^{\pm}(T)$.

\begin{algorithmic}[1]
\State \textit{Seed and aggregate the frontrunning set} (\textbf{HS1}, \textbf{HS2}).
Iterate over each transaction $T_{F,1}\in\mathsf{bkt}_j$ as a frontrunning seed in increasing position order.
A \textit{frontrunning set} is a position-ordered subset
$T_F=\{T_{F,1},\dots,T_{F,k_F}\}$
of $\mathsf{bkt}_j$ such that every $T_{F,i}$ with $i\geq2$ shares at least one signer with
$\mathsf{sig}(\{T_{F,1},\dots,T_{F,i-1}\})$,
and consecutive position gaps are at most $t$.

\State \textit{Match the backrunning set} (\textbf{HS1}, \textbf{HS2}). 
For each candidate $T_F$, scan $\mathsf{rev\_bkt}$ from positions strictly after $\mathsf{pos}(T_{F,k_F})$.
A \textit{backrunning set}
$T_B=\{T_{B,1},\dots,T_{B,k_B}\}$
is grown from each feasible backrunning transaction in position order, using the same position-gap rule as for $T_F$.
The pair $(T_F,T_B)$ is accepted if
\[
    \frac{\left|\sum \dy_F-\sum \dy_B\right|}
    {\max\left(\sum \dy_F,\sum \dy_B\right)}
    < \epsilon.
\]
If no $T_B$ satisfies this condition, the detector grows $T_F$ by the next transaction and retries; the seed is abandoned if $T_F$ cannot be extended further.

\State \textit{Check attacker linking} (\textbf{HS3}).
Confirm $(T_F,T_B)$ if at least one of the following conditions holds:
\begin{enumerate}[label=(\roman*),left=-0.1cm]
    \item \emph{Signer linking}: $\mathsf{sig}(T_F)\cap\mathsf{sig}(T_B)\neq\emptyset$.
    \item \emph{Owner linking}: $O_Y^{-}(T_B)\cap O_Y^{+}(T_F)\neq\emptyset$; that is, at least one token-$Y$ owner who acquires $Y$ in the frontrunning leg also sells $Y$ in the backrunning leg.
    \item \emph{Single-hop bridge transfer}: there exist a source $o_F\in O_Y^{+}(T_F)$, a sink $o_B\in O_Y^{-}(T_B)$, and one or more token-$Y$ transfers from $o_F$ to $o_B$ with aggregate amount $\beta$ that matches the front-side acquired amount $\sum \dy_F$ within tolerance $\epsilon$. Under \textbf{HS2}, this amount is equivalently close to the back-side sold amount $\sum \dy_B$. Each such transfer appears either (a) as an inner instruction within $T_F$ or $T_B$, or (b) as a standalone non-DEX transaction whose position lies strictly between $\mathsf{pos}(T_{F,k_F})$ and $\mathsf{pos}(T_{B,1})$.
\end{enumerate}
If none of these conditions holds, discard the candidate and continue scanning in Step~2.

\State \textit{Collect victims} (\textbf{HS1}, \textbf{HS3}).
Scan $\mathsf{bkt}_j$ for every transaction $T$ satisfying
\[
    \mathsf{pos}(T_{F,k_F}) < \mathsf{pos}(T) < \mathsf{pos}(T_{B,1})
\]
and
\[
    \mathsf{sig}(T)\cap\left(\mathsf{sig}(T_F)\cup\mathsf{sig}(T_B)\right)=\emptyset.
\]
Collect all such transactions into $T_V$.
\end{algorithmic}

If $|T_V|\geq1$, emit $(T_F,T_V,T_B)$ as a candidate sandwich; otherwise, discard it.
The detector then proceeds to the next frontrunning seed in position order and deduplicates emitted sandwiches using their canonicalized transaction-ID sets $(T_F,T_V,T_B)$ before producing the final output.

\subtitle{Parameters and complexity}
The algorithm has two main parameters: the relative amount tolerance $\epsilon$ and the intra-set position-gap threshold $t$; the values used in our evaluation are reported in \cref{sec:micro-benchmark}.
Let $n_j=|\mathsf{bkt}_j|$ and let $m$ denote the number of buckets.
The dominant cost of the detection loop is $O\!\left(\sum_j n_j^2\right)$, which becomes $O(n^2/m)$ under balanced buckets.
Although the worst-case complexity remains $O(n^2)$, the algorithm approaches linear time in practice when the empirical second moment of bucket sizes, $\sum_j n_j^2$, scales linearly with $n$. 
\section{Additional Details on Building Dataset} \label{app:build_dataset}
We first provide an overview of the noisy dataset collected from instance-level shape detection and entity attribution.
The dataset contains $24{,}492{,}276$ sandwiches from $763{,}403$ different entities, among which only $47.4\%$ are profitable, generating a total profit of $\$15{,}463{,}821$. This indicates that the dataset contains many non-sandwich network activities and their associated actors.
Moreover, as shown in \cref{fig:C_0_n_distribution}, at the entity level, $699{,}680$ ($91.65\%$) entities execute only 1--10 sandwich attacks.
Furthermore, entities with more sandwich attacks tend to achieve higher average profits. Only when $n_e \geq 100$ does the average profit per entity exceed $\$100$, suggesting that this threshold captures entities with non-trivial attack frequency and meaningful economic gains.

\subsection{Parameter and Sensitivity Analysis} \label{app:parameter-selection}

\begin{figure*}[!t]
\begin{minipage}[t]{\columnwidth}
    \centering
    \includegraphics[width=\linewidth]{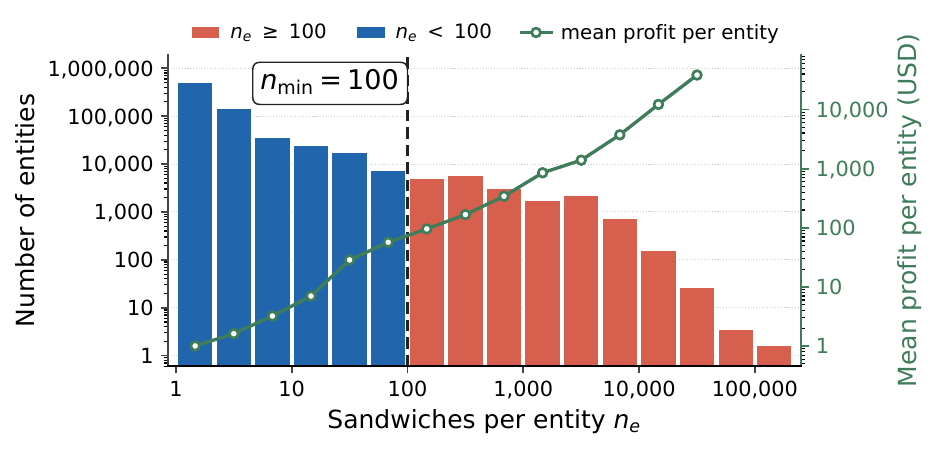}
    \caption{Sandwich-count distribution over the full attributed population across epochs 946--990. Bars (left axis) show the number of entities in each bucket, colored by whether the bucket exceeds $n_{\min}$; the line (right axis) shows the mean net \$ profit per entity in the same bucket. Both axes are logarithmic.}
    \label{fig:C_0_n_distribution}

    \vspace{\floatsep}
    \includegraphics[width=\linewidth]{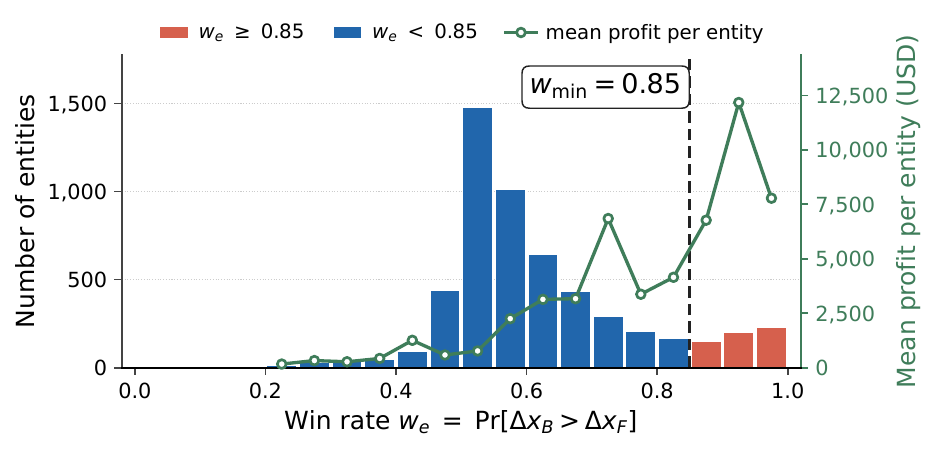}
    \caption{Win-rate distribution of the $5{,}489$ candidate entities with $n_e \geq n_{\min} = 100$ over epochs 946--990. Bars (left axis) show the number of entities in each bucket, colored by whether the bucket exceeds $w_{\min}$; the line (right axis) shows the mean net \$ profit per entity in the same bucket.}
    \label{fig:C_1_wr_distribution}
\end{minipage}\hfill
\begin{minipage}[t]{\columnwidth}
    \centering
    \includegraphics[width=\linewidth]{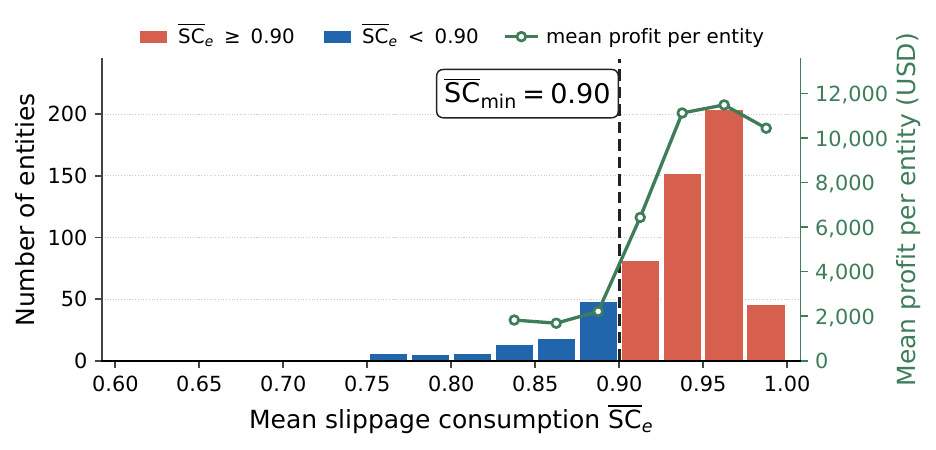}
    \caption{Slippage-consumption distribution of the $584$ entities passing the economic gate over epochs 946--990. Bars (left axis) show the number of entities in each bucket, colored by whether the bucket exceeds $\overline{\mathsf{SC}}_{\min}$; the line (right axis) shows the mean net \$ profit per entity in the same bucket.}
    \label{fig:C_2_sc_distribution}

    \vspace{\floatsep}
    \includegraphics[width=\linewidth]{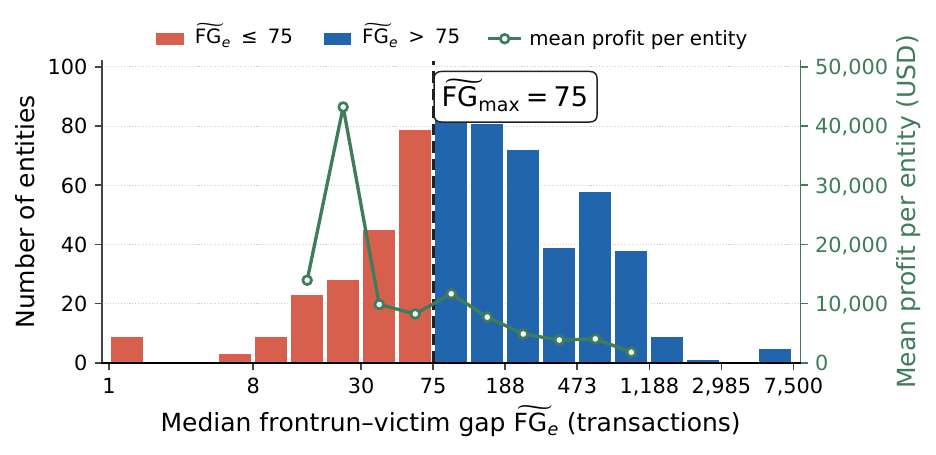}
    \caption{Frontrun-gap distribution of the $584$ entities. Bars (left axis) show the entity count, colored by whether the bucket satisfies $\widetilde{\mathsf{FG}}_{\max}$; the line (right axis) shows the mean net \$ profit per entity, omitting buckets with fewer than ten entities.}
    \label{fig:C_3_fg_distribution}
\end{minipage}
\end{figure*}

\subtitle{Threshold selection}
We use conservative operational thresholds to construct a high-confidence measurement set rather than to estimate an optimal classification boundary.
Each threshold is placed so that admission requires behavior that is hard to produce incidentally, which trades recall for precision: entities close to a boundary are excluded rather than admitted.
The values below are therefore reported as operating points, each motivated by the distribution of the signal it gates and by the capability that signal is meant to witness.
Because no complete ground-truth dataset exists, they should not be interpreted as uniquely optimal.

\begin{itemize}
\item $n_{\min} := 100$ gates \emph{frequency}. Dense trading produces sandwich-shaped sequences as a byproduct, and a handful of such sequences from one entity is not by itself evidence of deliberate execution. Requiring at least $100$ of them from the same entity over the three-month window removes low-frequency coincidental patterns, which \cref{fig:C_0_n_distribution} shows account for the overwhelming majority of the attributed population.

\item $w_{\min} := 0.85$ gates \emph{economic consistency over time}. An entity that sandwiches deliberately closes its position at a profit as a matter of routine, whereas an entity that merely happens to bracket other swaps does not. The criterion is consistency rather than magnitude: we require an entity's sandwiches to close profitably in at least $85\%$ of cases across the whole window. \cref{fig:C_1_wr_distribution} shows that the candidate pool separates on this axis, with a broad group below $0.85$ ($\sim89\%$ of entities) and a sparse group above it ($584$ entities, $\sim11\%$) whose density increases toward higher win rates; we place the threshold at that separation. After applying the economic gate, $584$ entities remain.

\item $\overline{\mathsf{SC}}_{\min} := 0.90$ is a conservative signal for \emph{transaction visibility}. Consuming most of a victim's declared slippage tolerance requires knowing that tolerance before the victim's transaction executes, so a high $\overline{\mathsf{SC}}_e$ witnesses visibility into pending transactions rather than profitability. As shown in \cref{fig:C_2_sc_distribution}, we place the threshold below the mode of the high-consumption group, because an attacker may deliberately leave margin for uncertainty in liquidity-pool state at execution time and we would rather admit that margin than require saturation.

\item $\widetilde{\mathsf{FG}}_{\max} := 75$ is an operational proxy for \emph{ordering capability}. Placing a frontrunning transaction a few positions ahead of its victim requires influence over ordering, whether through leader privileges, bundles, or fee competition, and the median gap measures how reliably an entity achieves it. \cref{fig:C_3_fg_distribution} places the bulk of the qualifying entities at $\widetilde{\mathsf{FG}}_e \leq 50$; we relax the threshold to $75$ so that entities that occasionally land farther from their victims are not excluded on the strength of a few positions.
\end{itemize}

\begin{figure}[!t]
    \centering
    \includegraphics[width=\linewidth]{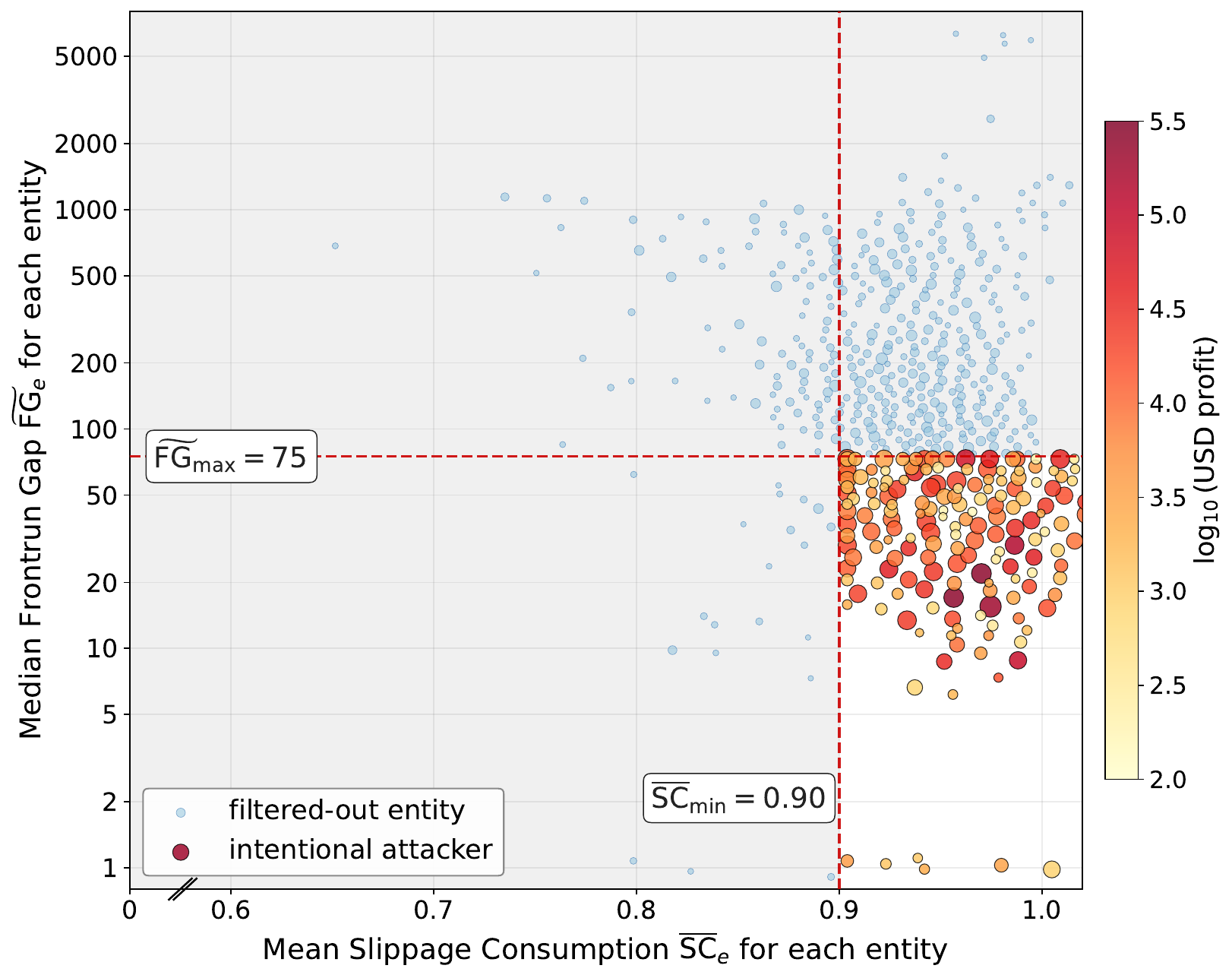}
    \caption{Scatter plot of the two capability signals for the $584$ entities that pass the economic gate. The horizontal axis shows the mean slippage consumption $\overline{\mathsf{SC}}_e$, and the vertical axis shows the median frontrun--victim gap $\widetilde{\mathsf{FG}}_e$ on a log scale, making the accepted region the white lower-right quadrant. Marker color encodes $\log_{10}$ of an entity's total net profit, while marker area encodes its sandwich count; entities failing either threshold are shown in pale blue.}
    \label{fig:C_5_slip_fg_totalprofit}
\end{figure}

\cref{fig:C_5_slip_fg_totalprofit} plots the $584$ entities that pass the economic gate in the $(\overline{\mathsf{SC}}_e, \widetilde{\mathsf{FG}}_e)$ space, with attack counts and profits encoded by the markers.
Entities in the lower-right region satisfying both capability thresholds are retained as the final sandwich attackers.
Most accepted entities sit well inside that region rather than against its edges, so moving either threshold slightly reclassifies only entities near the boundary; the sensitivity analysis below quantifies this.

\subtitle{Sensitivity analysis}
Our parameter choices may affect the number of detected attackers and sandwiches.
We therefore evaluate the robustness of the published settings by varying the capability thresholds $(\overline{\mathsf{SC}}_{\min}, \widetilde{\mathsf{FG}}_{\max})$ and the economic threshold $w_{\min}$, while fixing $n_{\min}=100$.

We first vary
$\overline{\mathsf{SC}}_{\min}\in\{0.85,0.90,0.95\}$ and
$\widetilde{\mathsf{FG}}_{\max}\in\{70,75,80\}$, fixing $w_{\min}=0.85$.
Because \textbf{HA1} has no tunable threshold, this analysis focuses on entities selected by \textbf{HA2--HA3}.
The baseline setting $(0.90,75)$ identifies $177$ attackers, $288{,}017$ sandwiches, and $\$2{,}779{,}996$ in net profit.
As shown in \cref{tab:appd-sensitivity}, the attacker count varies from $121$ to $200$ (a factor of $1.65$), while aggregate profit varies much less, from $\$2{,}286{,}498$ to $\$2{,}849{,}392$ (a factor of $1.25$).
Average profit per sandwich also remains stable ($\$9.36$--$\$11.78$).
Stricter settings mainly remove lower-profit entities: the strictest setting removes $56$ baseline attackers but only $17.8\%$ of the profit.
Of the two capability thresholds, $\overline{\mathsf{SC}}_{\min}$ has the larger effect on coverage, suggesting that overly strict slippage requirements may exclude valid attackers.

We next fix
$(\overline{\mathsf{SC}}_{\min},\widetilde{\mathsf{FG}}_{\max})=(0.90,75)$
and vary $w_{\min}\in\{0.80,0.85,0.90\}$.
Again, the attacker count is more sensitive than aggregate profit: it changes by a factor of $1.40$, while profit changes by only $1.16$.
Average profit per sandwich remains nearly unchanged ($\$9.49$--$\$9.69$).
The effect is asymmetric: relaxing $w_{\min}$ from $0.85$ to $0.80$ adds $24$ attackers contributing only $2.4\%$ of baseline profit, whereas tightening it to $0.90$ removes $33$ attackers responsible for $11.6\%$ of profit.
We therefore use $w_{\min}=0.85$ as a practical operating point, while noting that the analysis characterizes threshold dependence rather than proving optimality.

Overall, reasonable threshold variations affect the number of selected entities more than aggregate attack volume or profit, indicating that our main measurement conclusions are robust.
\cref{tab:appd-sensitivity} reports the pre-audit \textbf{HA2}--\textbf{HA3} subset, excluding \textbf{HA1}-only bundle entities and retaining entities later identified as false positives during the manual audit.

\begin{table}[!t]
\caption{Sensitivity of the attacker set to the three intent thresholds.
Each row rebuilds the dataset by varying one threshold while keeping the others fixed at their published values.
The published setting is marked $\dagger$.
$n_{\min}=100$ is fixed throughout.
\emph{Profit} denotes aggregate net \$ profit, and \emph{Avg./Att.} and \emph{Avg./Sw.} denote average profit per attacker and per sandwich, respectively.
Each row reports the entities selected by \textbf{HA2}--\textbf{HA3}, including potential false positives.}
\label{tab:appd-sensitivity}
\centering
\resizebox{\linewidth}{!}{\begin{tabular}{l r r r r r}
\toprule
\textbf{Setting} & \textbf{\# Attacker} & \textbf{\# Sandwich} & \textbf{Profit (\$)} & \textbf{Avg./Att.\ (\$)} & \textbf{Avg./Sw.\ (\$)} \\
\midrule
$(0.85,\ 70)$ & 178 & 274,500 & 2,619,472 & 14,716 & 9.54 \\
$(0.85,\ 75)$ & 190 & 295,409 & 2,799,261 & 14,733 & 9.48 \\
$(0.85,\ 80)$ & 200 & 304,310 & 2,849,392 & 14,247 & 9.36 \\
\addlinespace[2pt]
$(0.90,\ 70)$ & 165 & 267,108 & 2,600,206 & 15,759 & 9.73 \\
$\bm{(0.90,\ 75)^{\dagger}}$ & \textbf{177} & \textbf{288,017} & \textbf{2,779,996} & \textbf{15,706} & \textbf{9.65} \\
$(0.90,\ 80)$ & 187 & 296,918 & 2,830,127 & 15,134 & 9.53 \\
\addlinespace[2pt]
$(0.95,\ 70)$ & 121 & 194,171 & 2,286,498 & 18,897 & 11.78 \\
$(0.95,\ 75)$ & 128 & 207,254 & 2,387,397 & 18,652 & 11.52 \\
$(0.95,\ 80)$ & 133 & 210,116 & 2,398,758 & 18,036 & 11.42 \\
\midrule
$0.80$ & 201 & 300,230 & 2,848,007 & 14,169 & 9.49 \\
$\bm{0.85^{\dagger}}$ & \textbf{177} & \textbf{288,017} & \textbf{2,779,996} & \textbf{15,706} & \textbf{9.65} \\
$0.90$ & 144 & 253,640 & 2,458,285 & 17,071 & 9.69 \\
\bottomrule
\end{tabular}
}
\end{table}

\subsection{Details on Dataset Validation} \label{app:validate-dataset}

We provide details on the two experiments as follows:

\subtitle{Experiment I: instance-level inspection}
This experiment examines whether each reported sandwich instance truly belongs to its assigned sandwich variant.
Cases are sampled from the sandwich dataset and presented in shuffled order. Reviewers inspect only the raw on-chain records of each instance, i.e., the frontrunning, victim, and backrunning transactions that constitute the sandwich, so that they cannot identify the assigned variant in advance.
An instance is accepted only if all six of the following conditions hold:

\begin{enumerate}[label=\textbf{S\arabic*.}, leftmargin=*]
    \item \textbf{Common actor.} The frontrunning and backrunning transactions are linked to the same
    actor through one of the three mechanisms in \textbf{HS3}: a shared signer, a shared token-$Y$
    owner, or a bridge transfer between them. The reviewer checks the specific mechanism claimed by
    the detector, rather than merely verifying that some link exists.
    \item \textbf{Round trip in one pool.} All legs trade the same $(X,Y)$ pool, with $T_F$ buying
    token $Y$ and $T_B$ selling it back.
    \item \textbf{Third-party victim.} At least one transaction between $T_F$ and $T_B$ trades in the
    same direction as $T_F$ and is signed by an address that is neither the attacker nor, where
    identifiable, controlled by the attacker.
    \item \textbf{Inventory closure.} The amount of token $Y$ returned in $T_B$ matches the amount
    acquired in $T_F$ within $\epsilon$. Reviewers assess closure in substance: the pool reprices
    between the two legs, and several venues charge fees in kind, so the amounts are rarely identical.
    \item \textbf{Ordering.} Within the ordering window, all transactions in $T_F$ precede all
    transactions in $T_V$, which in turn precede all transactions in $T_B$; consecutive transactions
    within $T_F$ or $T_B$ are separated by at most $t$ positions.
    \item \textbf{Real swaps.} Every leg is an actual swap. Liquidity provision, pool creation, and
    router bookkeeping legs are rejected even when their balance changes resemble those of a swap.
\end{enumerate}
A sample is additionally checked against its assigned variant: a cross-block instance must span multiple slots, a multi-split instance must contain multiple frontrunning or backrunning transactions, and a signer-changing instance must be linked by rule~(ii) or~(iii) of \textbf{HS3} rather than a shared signer.

\subtitle{Experiment II: attacker-level inspection}
This experiment evaluates whether flagged entities are genuine sandwich attackers or engage in other activities.
For each entity, reviewers inspect its address, active period, attributed sandwich count, interacted pools and tokens, ten randomly sampled sandwich instances rendered leg by leg, and transaction-history samples from three points during its activity period.
Reviewers are blinded to both the \textbf{HA3} metrics and whether the entity passed our detection gates.
Reviewers evaluate five criteria:

\begin{enumerate}[label=\textbf{A\arabic*.}, leftmargin=*]
    \item \textbf{Adversarial round trip.} The entity opens and closes a position in the same pool, with a third-party trade in the same direction between the two legs.
    \item \textbf{Victim harm.} The frontrunning leg worsens the victim's execution, while the entity profits from the resulting price movement.
    \item \textbf{Repetition.} The behavior recurs across blocks, pools, and counterparties, indicating a systematic strategy.
    \item \textbf{Economic coherence.} The entity is profitable over the observation window and closes its inventory rather than accumulating positions.
    \item \textbf{No benign explanation.} The behavior is not better explained by arbitrage, market making, liquidation, aggregator routing, or ordinary trading.
\end{enumerate}

An entity is confirmed if most sampled instances are unambiguous sandwiches, its broader behavior indicates repeated execution (\textbf{A3} or \textbf{A4}), and no benign explanation applies (\textbf{A5}).
Conversely, rejecting an entity requires evidence that an alternative explanation better fits its overall behavior.

Each of the three reviewers provided a primary verdict for every entity and, in an independent second pass over the same frozen evidence, a second verdict.
The two verdicts agreed on $524$ of the $531$ (entity, reviewer) pairs ($98.7\%$), indicating consistent application of the criteria.
Across reviewers, all three agreed on $169$ of the $177$ entities ($95.5\%$), with pairwise agreement ranging from $96.0\%$ to $98.3\%$.
The eight disputed entities were adjudicated by a fourth reviewer, who overrode the majority verdict in five cases.
All disagreements concerned benign explanations (\textbf{A5}), rather than whether the sampled instances were sandwiches (\textbf{A1}--\textbf{A2}).
The audit confirms $170$ of the $177$ entities and rejects $7$, all of which are token-launch sniper bots on Pump.fun whose bracketing trades result from launch competition rather than victim targeting.
The $4.0\%$ rejection rate bounds the false-positive rate of \textbf{HA2}--\textbf{HA3} among selected entities.

\section{Additional Results of Measurement} \label{app:statistic}
\subsection{Costs, Transaction Fees and Tips}

\begin{figure}[!t]
    \centering
    \includegraphics[width=\linewidth]
    {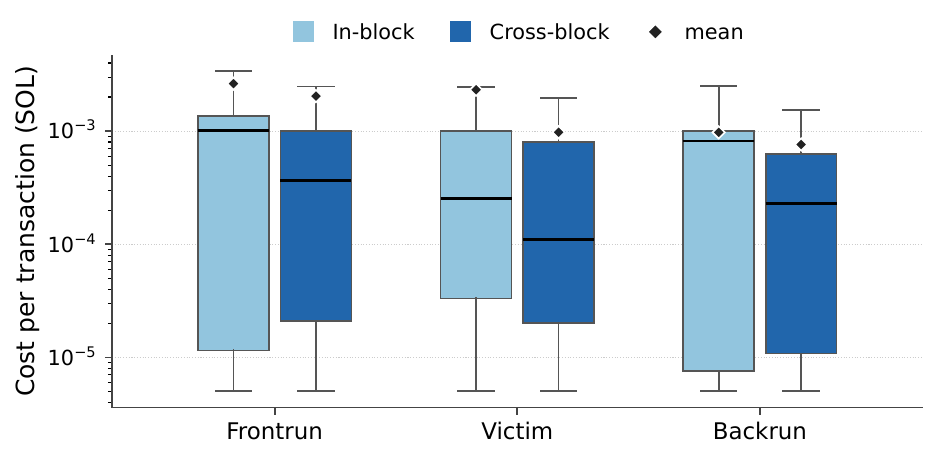}
    \caption{Transaction costs (\$SOL) of frontrunning, victim, and backrunning transactions for in-block and cross-block sandwiches. Costs include transaction fees and Jito tips.}
    \label{fig:tx_fee}
\end{figure}

We quantify the execution costs of sandwich attacks using transaction fees and Jito tips.
Each adversarial transaction pays an average fee of $1.2\times10^{-3}$~\$SOL, amounting to $695$~\$SOL in total.
For attacks submitted through Jito bundles, attackers pay additional tips to validators via Jito, averaging $8.7\times10^{-3}$~\$SOL per tipped transaction and totaling $150$~\$SOL.
Overall, these costs sum to $846$~\$SOL, representing only $2.4\%$ of the total profit.

We further analyze the execution costs of sandwich transactions, focusing on the difference between frontrunning and backrunning legs.
We define the cost of each transaction as the sum of its transaction fee and, where the transaction landed in a Jito bundle, the bundle tip it paid; a bundle's tip is attributed to the transaction whose signer appears among the bundle's tippers rather than spread across every transaction in the bundle.
As shown in \cref{fig:tx_fee}, frontrunning transactions generally incur higher costs, with median costs of $1.0\times10^{-3}$~\$SOL and $3.7\times10^{-4}$~\$SOL for in-block and cross-block sandwiches, respectively, as attackers need to bid for priority and favorable ordering to place them before victim transactions.

For in-block sandwiches, backrunning transactions incur costs comparable to those of frontrunning transactions, with a median of $0.8\times10^{-3}$~\$SOL.
This suggests that attackers bid aggressively for backrunning transactions in these sandwiches, likely to keep the two attack legs close within the same block and reduce execution risk.
The exact ordering, however, may still be constrained by account balances and attacker-specified parameters such as slippage limits.

In contrast, for cross-block sandwiches, the median cost of backrunning transactions drops to only $2.3\times10^{-4}$~\$SOL.
This is because attackers in most cross-block sandwiches tolerate a larger distance between the two attack legs and do not need to close their positions immediately.
Therefore, these attacks require less aggressive fee bidding for backrunning transactions to obtain immediate priority.

\textit{Takeaway}: Sandwich attacks incur negligible execution costs relative to extracted profits, while cost patterns reflect different bidding strategies between in-block and cross-block sandwiches. Frontrunning transactions mostly require higher bids to obtain priority over victim transactions.

\subsection{Profit Distribution}

\begin{figure}[!t]
    \centering
    \includegraphics[width=\linewidth]{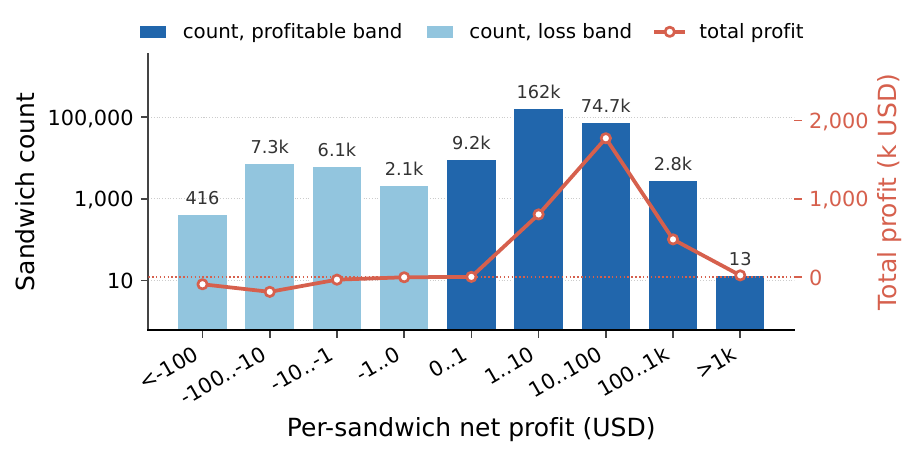}
    \caption{Distribution of sandwich volume and total profit across different per-sandwich profit ranges in our dataset.}
    \label{fig:profit-bin}
\end{figure}

\cref{fig:profit-bin} shows the distribution of sandwich counts and total profit across different per-sandwich profit ranges. Most sandwiches fall into low-to-moderate profit ranges, especially $1$--$10$ USD ($162{,}443$ instances) and $10$--$100$ USD ($74{,}686$ instances), while extreme gains and losses are rare. Notably, sandwiches in the $10$--$100$ USD range contribute the majority of total profit, amounting to $\$1{,}773{,}459$ ($63.9\%$), suggesting that aggregate profits are primarily driven by repeatedly capturing moderate gains.

\textit{Takeaway}: Individual sandwich attacks are predominantly concentrated in the $1$--$10$ USD profit range, while higher-profit sandwiches contribute more to the total profit.

\subsection{On-chain Program Usage}

\begin{figure}
    \centering
    \includegraphics[width=\linewidth]
    {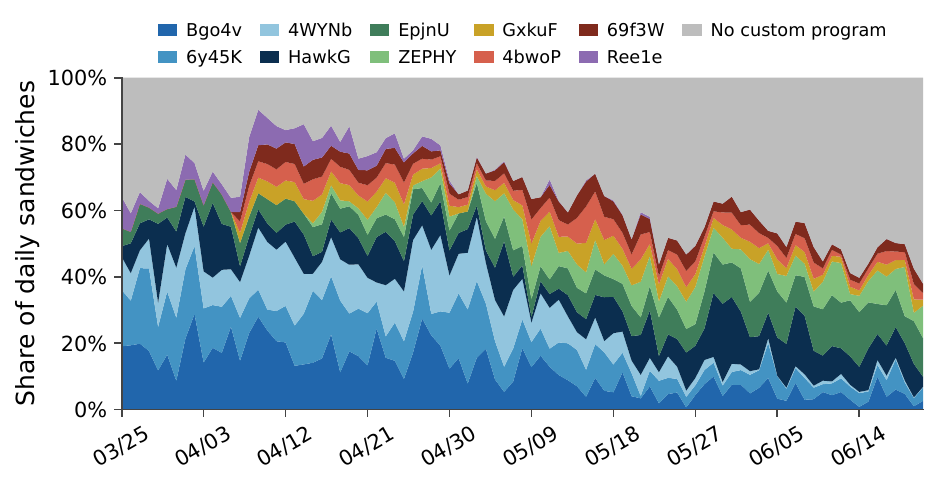}
    \caption{Daily share of sandwich attacks executed through the top-10 most frequently used attacker custom programs.}
    \label{fig:program}
\end{figure}

We examine the programs invoked by attackers in frontrunning and backrunning transactions. Programs with known functionalities are labeled according to public annotations from \textit{Solscan}~\cite{Solscan}. Excluding commonly used Solana programs~\cite{SolanaCoreProgram} (e.g., the Token Program, Compute Budget, and System Program), Pump.fun programs~\cite{pumpfunProgram,pumpfunAMMProgram} are the most frequently involved, appearing in $45.8\%$ of all sandwich attacks and associated with $230$ attackers, consistent with Pump.fun being the most prevalent venue. This suggests that a substantial fraction of attackers directly interact with official DEX programs for simplicity.

A subset of attackers relies on custom programs to execute a large number of sandwich attacks. \cref{fig:program} shows the daily share of sandwich volume contributed by the top-10 most frequently used programs with unknown functionality.
These programs are typically used by only a small group of attackers, suggesting potential associations among them.
Collectively, they appear in $67.1\%$ of all sandwich attacks and are associated with $64.5\%$ of the total profit, indicating that some sophisticated attackers encapsulate their attack logic into custom programs and repeatedly leverage them for profitable sandwich execution. \cref{tab:appd-prog} provides the addresses and summary statistics of these programs.

\textit{Takeaway}: Some attackers encapsulate sophisticated strategies into custom programs that repeatedly execute sandwich attacks, with a small number of such programs accounting for a large share of attack volume and profit. 
\section{Additional Details on Attacker Profile} \label{app:attacker-profile}
\begin{table}[!t]
  \caption{Fee fingerprints of the three attack mechanics, one representative attacker each. Fees are per adversarial transaction, in multiples of Solana's base network fee ($5\times10^{-6}$~\$SOL); \emph{Fee/profit} is total fees paid over gross profit.}
  \label{tab:fee-fingerprint}
  \centering
  \footnotesize
  \setlength{\tabcolsep}{4pt}
  \begin{tabular}{l c c c}
  \toprule
                                  & \attacker{HwGqF} & \attacker{HqXf7} & \attacker{E45YL} \\
  Mechanic                        & \textbf{Type I}  & \textbf{Type II} & Fee Racing           \\
  \midrule
  \# Sandwiches                   & $522$            & $9{,}606$        & $21{,}622$       \\
  Profit (\$)                     & $3{,}132$        & $267{,}108$      & $197{,}152$      \\
  $\eta^{\max}_a$                 & $356.4\times$    & $23.9\times$     & $1.3\times$      \\
  Cross-block share               & $1.9\%$          & $32.3\%$         & $74.4\%$         \\
  $\widetilde{\mathsf{FG}}$       & $1$              & $24$             & $14$             \\
  \midrule
  Frontrun fee                    & $1.2\times$      & $128\times$      & $700\times$      \\
  Backrun fee                     & $19.8\times$     & $129\times$      & $159\times$      \\
  Fee / sandwich (\$SOL)          & $1.1\!\times\!10^{-4}$ & $1.3\!\times\!10^{-3}$ & $4.3\!\times\!10^{-3}$ \\
  Fee / profit                    & $0.14\%$         & $0.37\%$         & $3.8\%$          \\
  \bottomrule
  \end{tabular}
\end{table}

\subsection{Permutation Test for Team 2} \label{app:permutation}

\cref{eq:enrichment} uses a fixed threshold but does not quantify how often chance alone could produce such a large ratio.
We therefore test the three most profitable Team~2 attackers against a null model that preserves each attacker's activity while breaking its alignment with the leader schedule.
Specifically, we shift the attacker's entire leader-rotation sequence by a random offset within its active span, preserving sandwich count, burst structure, and activity window exactly.
The permutation unit is the rotation rather than the sandwich.

Our test statistic is the maximum co-occurrence count over all $793$ validators and five offsets, incorporating this search directly into the null distribution.
Across $10{,}000$ permutations, none matches the observed values:
\attacker{HqXf7} co-occurs with \validator{E5UXk} $659$ times at $\delta=+1$ versus a null maximum of $399$; the corresponding values are $616$ versus $396$ for \attacker{7CtW3}, and $625$ versus $390$ for \attacker{7nCRb}.
All three yield $p=10^{-4}$, the resolution limit of $10{,}000$ permutations, and $q=3\times10^{-4}$ after Bonferroni correction, indicating that these associations are highly unlikely to arise by chance.

\subsection{Attacker Profile Comparison} \label{app:attacker-comparison}

\cref{tab:fee-fingerprint} contrasts one representative attacker for each execution mechanism, and their fee profiles clearly distinguish them.

\attacker{HwGqF} (\textbf{Type I}) pays almost no priority fee (only $1.2\times$ the base fee on $T_F$), yet places every frontrunning transaction immediately before the victim ($\widetilde{\mathsf{FG}}=1$), indicating no need to bid for tight placement.
\attacker{HqXf7} (\textbf{Type II}) bids $128\times$ the base fee on both legs, competing for favorable ordering rather than controlling it.
\attacker{E45YL}, with no validator association ($\eta^{\max}_a = 1.3$), pays $700\times$ the base fee on $T_F$ versus $159\times$ on $T_B$ and spends $3.8\%$ of its gross profit on fees, an order of magnitude more than the other two, while achieving the lowest profit per sandwich despite the largest volume.
In contrast, validator-associated attackers need not rely on high frontrunning fees.

\subsection{Profiling Team 3} \label{app:attacker-team-3}

Attacker \attacker{F4qeu} is the sole member of Team~3.
It exhibits high enrichment ratios with $6$ validators, and its statistics closely match the \textbf{Type II} mechanism in \cref{sec:collude-mechanism}.
\attacker{F4qeu} executes $5{,}441$ sandwiches and earns $1{,}787$~\$SOL ($\$142{,}989$), making it the fifth most profitable attacker and accounting for $5.2\%$ of the total profit.
All attacks are signer-changing: $T_F$ is signed by \attacker{6LL3f} and $T_B$ by \attacker{F4qeu}, as described in \cref{sec:measure_evasive}.
It achieves a $92\%$ win rate, $\overline{\mathsf{SC}} \approx 0.97$, and $\widetilde{\mathsf{FG}} = 23$ positions, with only $5.9\%$ of sandwiches crossing leader rotations.

Of the $5{,}122$ sandwiches completed within a single leader rotation, only $1$ ($0.02\%$) lands in a rotation led by one of the $6$ associated validators ($\delta=0$).
By contrast, one of them leads the next rotation in $1{,}634$ cases ($31.9\%$), the following rotation in $799$ cases ($15.6\%$), and the preceding rotation in $274$ cases ($5.4\%$).
Thus, \attacker{F4qeu} consistently transacts ahead of its associated validators rather than during their rotations, closely matching the \textbf{Type II} mechanism.
Its fee profile supports this interpretation: \attacker{F4qeu} pays $110\times$ Solana's base fee per sandwich ($1.1\times10^{-3}$~\$SOL for the two adversarial transactions), comparable to Team~2's $125\times$, whereas \attacker{KKKzQ} pays only the base fee ($1.0\times$) with no priority fee.
Together with $\widetilde{\mathsf{FG}} = 23$ rather than $1$, this is consistent with bidding for placement rather than directly controlling transaction ordering.

The $6$ associated validators, \validator{LFGGG}, \validator{Topjg}, \validator{5fSQd}, \validator{Buonu}, \validator{6gL3u}, and \validator{Sh1ro}, are uniformly small block producers: none of them leads more than $0.027\%$ of the slots in our window, and together they account for $0.103\%$. Team~2's $9$ validators total $0.355\%$ and include three that individually exceed $0.09\%$, while \validator{BfgMd} alone leads $0.057\%$ (\cref{tab:appd-validator}).
After normalization by their share of leader slots, these $6$ validators exhibit the highest offset-specific enrichment ratios outside Team~1.
 
\section{Lookup Tables for Involved Addresses} \label{app:address}
For reference, we provide the on-chain identities and additional statistics for every attacker, validator, and program mentioned in this work.
Throughout the paper, addresses are abbreviated to their first five characters and color-coded by role: \attacker{pink} for attackers (signers) and \validator{blue} for validators (leaders).
\cref{tab:appd-attacker} lists the attackers, except for \attacker{6LL3f} (\href{https://solscan.io/account/6LL3fqD5sHZRthyrUqeRfz8iEV7E3XSL1SQzFHJGLCcF}{\path{6LL3fqD5sHZRthyrUqeRfz8iEV7E3XSL1SQzFHJGLCcF}}), which signs the frontrun transactions of \attacker{F4qeu}'s signer-changing sandwiches (\cref{sec:measure_evasive}).
\cref{tab:appd-validator} lists the validators.
\cref{tab:appd-prog} lists custom programs.

\begin{table*}[!t]
\setlength{\abovecaptionskip}{2pt}
\caption{Attackers named in this paper, over epochs 946--990: the $20$ most profitable (upper block) and those discussed elsewhere in the text (lower block). \emph{WR} is the \$SOL-denominated win rate, $\widetilde{\mathsf{FG}}$ the median frontrun gap in positions.}
\label{tab:appd-attacker}
\centering
\renewcommand{\arraystretch}{0.9}
\footnotesize
\setlength{\tabcolsep}{4pt}
\begin{tabular}{l l r r r r r r r}
\toprule
\textbf{ID} & \textbf{Attacker address} & \textbf{\#~Sw} & \textbf{Profit (\$)} & \textbf{Avg.\ (\$)} & \textbf{WR (\%)} & $\overline{\mathsf{SC}}$ & $\widetilde{\mathsf{FG}}$ & $\Pr[\mathsf{FG}{=}1]$ (\%) \\
\midrule
    \attacker{7CtW3} & \href{https://solscan.io/account/7CtW3vMTyNm9u8ByWWoTjGg7XYZteUjYwjEevHypVHb4}{\texttt{7CtW3vMTyNm9u8ByWWoTjGg7XYZteUjYwjEevHypVHb4}} & $9{,}611$ & $274{,}538$ & $28.56$ & $92.1$ & $0.97$ & $22$ & $5.8$ \\
    \attacker{HqXf7} & \href{https://solscan.io/account/HqXf7BH8F35yyZnRrCMgGgj2yWUqdr8nGvH7ZC9xW1HB}{\texttt{HqXf7BH8F35yyZnRrCMgGgj2yWUqdr8nGvH7ZC9xW1HB}} & $9{,}606$ & $267{,}108$ & $27.81$ & $91.8$ & $0.98$ & $24$ & $5.1$ \\
    \attacker{7nCRb} & \href{https://solscan.io/account/7nCRbePZDbVyybQjZx5qXFh4NnBadVNSV13Djef6z7R2}{\texttt{7nCRbePZDbVyybQjZx5qXFh4NnBadVNSV13Djef6z7R2}} & $9{,}249$ & $266{,}300$ & $28.79$ & $91.9$ & $0.97$ & $22$ & $5.5$ \\
    \attacker{E45YL} & \href{https://solscan.io/account/E45YLW6LV2GdvPu4HgpBMZF4veGmUqbK6hs2W3ykx2s1}{\texttt{E45YLW6LV2GdvPu4HgpBMZF4veGmUqbK6hs2W3ykx2s1}} & $21{,}622$ & $197{,}152$ & $9.12$ & $98.2$ & $0.97$ & $14$ & $10.8$ \\
    \attacker{F4qeu} & \href{https://solscan.io/account/F4qeu5kVdwepwsY1JwSHQ56G5wPJ11bpPKGeewbujDRK}{\texttt{F4qeu5kVdwepwsY1JwSHQ56G5wPJ11bpPKGeewbujDRK}} & $5{,}441$ & $142{,}989$ & $26.28$ & $92.4$ & $0.97$ & $23$ & $6.3$ \\
    \attacker{93kgx} & \href{https://solscan.io/account/93kgxYKex5wPyEkjH9P4KspLFAi3fdWBkw8vZce51pbp}{\texttt{93kgxYKex5wPyEkjH9P4KspLFAi3fdWBkw8vZce51pbp}} & $2{,}635$ & $91{,}123$ & $34.58$ & $91.7$ & $0.98$ & $9$ & $17.3$ \\
    \attacker{7q15W} & \href{https://solscan.io/account/7q15WZ4iSUDvqfs5Kdh9bfptkQhs6qKUyCUq6GY6PGxg}{\texttt{7q15WZ4iSUDvqfs5Kdh9bfptkQhs6qKUyCUq6GY6PGxg}} & $5{,}536$ & $68{,}502$ & $12.37$ & $96.4$ & $0.95$ & $71$ & $3.2$ \\
    \attacker{8qAsH} & \href{https://solscan.io/account/8qAsHZNPsWriCcPfkjcDwTSM5iWHK84RWUXL5V3ZSX1F}{\texttt{8qAsHZNPsWriCcPfkjcDwTSM5iWHK84RWUXL5V3ZSX1F}} & $1{,}684$ & $47{,}385$ & $28.14$ & $89.4$ & $0.97$ & $34$ & $5.2$ \\
    \attacker{6m4bq} & \href{https://solscan.io/account/6m4bqcJyyrvSoyi4hDs4UktW2VarSyJ8caTrPCU2NwR}{\texttt{6m4bqcJyyrvSoyi4hDs4UktW2VarSyJ8caTrPCU2NwR}} & $1{,}584$ & $45{,}914$ & $28.99$ & $89.6$ & $0.97$ & $31$ & $5.5$ \\
    \attacker{iK7Bm} & \href{https://solscan.io/account/iK7BmyUoFm2GDXfXSi61u94kJXSFyknFnGFQukbF2bb}{\texttt{iK7BmyUoFm2GDXfXSi61u94kJXSFyknFnGFQukbF2bb}} & $3{,}766$ & $45{,}134$ & $11.98$ & $90.9$ & $0.96$ & $23$ & $5.8$ \\
    \attacker{2fNPN} & \href{https://solscan.io/account/2fNPNJKE3ny6b5Vo1wdfa7J7KqYNjeyBM3PbGGSJ398r}{\texttt{2fNPNJKE3ny6b5Vo1wdfa7J7KqYNjeyBM3PbGGSJ398r}} & $3{,}184$ & $41{,}149$ & $12.92$ & $98.9$ & $0.96$ & $73$ & $3.8$ \\
    \attacker{C7y4i} & \href{https://solscan.io/account/C7y4i7Pcir9xmotVyUb3S9Mz1cnjmpxGKyGDj7vWnoza}{\texttt{C7y4i7Pcir9xmotVyUb3S9Mz1cnjmpxGKyGDj7vWnoza}} & $3{,}633$ & $39{,}978$ & $11.00$ & $98.1$ & $0.96$ & $63$ & $3.8$ \\
    \attacker{FSSFn} & \href{https://solscan.io/account/FSSFn3JDeo68dyyzuzSCEYiymXwD82iXrPKG4nqdSfFE}{\texttt{FSSFn3JDeo68dyyzuzSCEYiymXwD82iXrPKG4nqdSfFE}} & $1{,}149$ & $38{,}414$ & $33.43$ & $93.0$ & $0.97$ & $23$ & $5.5$ \\
    \attacker{DPwH9} & \href{https://solscan.io/account/DPwH9aWrYGSBqMiPNLMW4Hti1k1xgq64t781eycfLCp5}{\texttt{DPwH9aWrYGSBqMiPNLMW4Hti1k1xgq64t781eycfLCp5}} & $5{,}643$ & $36{,}158$ & $6.41$ & $91.3$ & $0.96$ & $74$ & $3.1$ \\
    \attacker{RTYiz} & \href{https://solscan.io/account/RTYizu6bjvFTBfiS56cEoqkKRqk5xa5VBKsHQUeUNDs}{\texttt{RTYizu6bjvFTBfiS56cEoqkKRqk5xa5VBKsHQUeUNDs}} & $2{,}403$ & $34{,}693$ & $14.44$ & $98.1$ & $0.96$ & $33$ & $6.6$ \\
    \attacker{hnu5i} & \href{https://solscan.io/account/hnu5iBK8UoHb51UFsH1RYTUAYdrhjHvV5YMTf9T1CYN}{\texttt{hnu5iBK8UoHb51UFsH1RYTUAYdrhjHvV5YMTf9T1CYN}} & $1{,}127$ & $34{,}566$ & $30.67$ & $94.2$ & $0.96$ & $9$ & $17.7$ \\
    \attacker{7Fovy} & \href{https://solscan.io/account/7FovysP3MGZjFb2MRPtQPn27Ntejdjot2u2WAyL1fUaA}{\texttt{7FovysP3MGZjFb2MRPtQPn27Ntejdjot2u2WAyL1fUaA}} & $1{,}173$ & $31{,}815$ & $27.12$ & $86.3$ & $0.95$ & $33$ & $4.1$ \\
    \attacker{Meskx} & \href{https://solscan.io/account/MeskxyRYaBhYERcNP2zLVTqFVR43TMX4MihyH7AU4XN}{\texttt{MeskxyRYaBhYERcNP2zLVTqFVR43TMX4MihyH7AU4XN}} & $3{,}152$ & $31{,}457$ & $9.98$ & $91.9$ & $0.95$ & $44$ & $4.9$ \\
    \attacker{undwZ} & \href{https://solscan.io/account/undwZZbXFTXAizTeeNpmygJDa4pWopEr1UCDSWpyo4y}{\texttt{undwZZbXFTXAizTeeNpmygJDa4pWopEr1UCDSWpyo4y}} & $2{,}531$ & $29{,}075$ & $11.49$ & $97.7$ & $0.96$ & $20$ & $7.7$ \\
    \attacker{AYo5y} & \href{https://solscan.io/account/AYo5yYa5h2i2iCrsdLNFbtS8DAvwWtiAj3KPurx2DKch}{\texttt{AYo5yYa5h2i2iCrsdLNFbtS8DAvwWtiAj3KPurx2DKch}} & $4{,}756$ & $26{,}536$ & $5.58$ & $94.9$ & $0.95$ & $26$ & $6.4$ \\
    \midrule
    \attacker{DDm1B} & \href{https://solscan.io/account/DDm1Bc9KuXB7Q2UbxyMRLGmbcV2J93xmiWDPt7Edhqbs}{\texttt{DDm1Bc9KuXB7Q2UbxyMRLGmbcV2J93xmiWDPt7Edhqbs}} & $1{,}410$ & $24{,}724$ & $17.53$ & $85.6$ & $0.98$ & $55$ & $4.7$ \\
    \attacker{4hASK} & \href{https://solscan.io/account/4hASKAobJourFvMS5SktVhB8B4mnPXUzekdS3ihm1VGg}{\texttt{4hASKAobJourFvMS5SktVhB8B4mnPXUzekdS3ihm1VGg}} & $1{,}439$ & $23{,}585$ & $16.39$ & $86.1$ & $0.97$ & $44$ & $5.1$ \\
    \attacker{F8Loq} & \href{https://solscan.io/account/F8LoqWUjjbD3xqHfrYAffPZMCoNjwbB1jQC3k6MWgfbs}{\texttt{F8LoqWUjjbD3xqHfrYAffPZMCoNjwbB1jQC3k6MWgfbs}} & $1{,}399$ & $23{,}329$ & $16.68$ & $86.1$ & $0.97$ & $51$ & $4.6$ \\
    \attacker{hnu69} & \href{https://solscan.io/account/hnu69n6P5CgYXCtUKii9wgamqtDeTVHY3TVJ6HKt7wC}{\texttt{hnu69n6P5CgYXCtUKii9wgamqtDeTVHY3TVJ6HKt7wC}} & $116$ & $15{,}622$ & $134.67$ & $99.1$ & $0.98$ & $8$ & $19.0$ \\
    \attacker{Bm3k3} & \href{https://solscan.io/account/Bm3k3LRDAYSH9PdjsMHoP58VPZJ7NzTTi6wBGfXBxya2}{\texttt{Bm3k3LRDAYSH9PdjsMHoP58VPZJ7NzTTi6wBGfXBxya2}} & $417$ & $3{,}889$ & $9.33$ & $97.1$ & $0.97$ & $66$ & $3.4$ \\
    \attacker{2YMM3} & \href{https://solscan.io/account/2YMM3oZ9g6Dw4MBbj7yHQ9EaKRAKstDTMdPBk3LmH7hD}{\texttt{2YMM3oZ9g6Dw4MBbj7yHQ9EaKRAKstDTMdPBk3LmH7hD}} & $64$ & $3{,}368$ & $52.62$ & $100.0$ & $0.96$ & $1$ & $98.4$ \\
    \attacker{HwGqF} & \href{https://solscan.io/account/HwGqFnPY6H2sGFoDUMYqr63geoR6Tb8yrfnKGLMnARzj}{\texttt{HwGqFnPY6H2sGFoDUMYqr63geoR6Tb8yrfnKGLMnARzj}} & $522$ & $3{,}132$ & $6.00$ & $100.0$ & $0.98$ & $1$ & $98.9$ \\
    \attacker{KKKzQ} & \href{https://solscan.io/account/KKKzQmS38mSxHu7AaasGghGgVqoEt2DS8M5AcBMVK3j}{\texttt{KKKzQmS38mSxHu7AaasGghGgVqoEt2DS8M5AcBMVK3j}} & $2{,}038$ & $891$ & $0.44$ & $98.8$ & $1.00$ & $1$ & $99.3$ \\
\bottomrule
\end{tabular}
\end{table*}

\begin{table*}[!t]
\setlength{\abovecaptionskip}{2pt}
\caption{Validators identified in the association analysis (\cref{sec:attacker-and-validator}), for reference only. The associations reflect observed attacker behavior and are not direct evidence of validator misconduct, intent, or collusion. \emph{Stake} is each validator's share of the activated stake at epoch~956, and \emph{Slots} its share of all leader slots over epochs 946--990; ``--'' denotes missing data.}
\label{tab:appd-validator}
\centering
\renewcommand{\arraystretch}{0.9}
\footnotesize
\setlength{\tabcolsep}{4pt}
\begin{tabular}{l l r r}
\toprule
\textbf{ID} & \textbf{Validator address} & \textbf{Stake (\%)} & \textbf{Slots (\%)} \\
\midrule
    \validator{2pCxb} & \href{https://solscan.io/account/2pCxbAfUEwuL2k9Fiz3xnronPqRnXsuz9XV76ddq2GEt}{\texttt{2pCxbAfUEwuL2k9Fiz3xnronPqRnXsuz9XV76ddq2GEt}} & $0.016$ & $0.007$ \\
    \validator{5fSQd} & \href{https://solscan.io/account/5fSQdv4zsAJNx6RKpGho6sL6rY6a8nziaqcmwaRJB9NE}{\texttt{5fSQdv4zsAJNx6RKpGho6sL6rY6a8nziaqcmwaRJB9NE}} & $0.013$ & $0.022$ \\
    \validator{6gL3u} & \href{https://solscan.io/account/6gL3uHvuUjaPp9mTBf2VZ4tpKiYhbWyPrAPboGByzEHd}{\texttt{6gL3uHvuUjaPp9mTBf2VZ4tpKiYhbWyPrAPboGByzEHd}} & $0.006$ & $0.011$ \\
    \validator{6vG7f} & \href{https://solscan.io/account/6vG7fgweSfvY7JRViG4HwKgV9u6JKhMpf2bqr6TKNjUW}{\texttt{6vG7fgweSfvY7JRViG4HwKgV9u6JKhMpf2bqr6TKNjUW}} & $0.103$ & $0.091$ \\
    \validator{8a4ju} & \href{https://solscan.io/account/8a4juhtQScHcXPAcqVF3otxLMqxZMDALcE3FEVGBnKu8}{\texttt{8a4juhtQScHcXPAcqVF3otxLMqxZMDALcE3FEVGBnKu8}} & $0.044$ & $0.036$ \\
    \validator{8cqck} & \href{https://solscan.io/account/8cqck84coxk8TGXYBD95QosKCEA6fKwXLevcEv3oGmu8}{\texttt{8cqck84coxk8TGXYBD95QosKCEA6fKwXLevcEv3oGmu8}} & $0.103$ & $0.095$ \\
    \validator{BfgMd} & \href{https://solscan.io/account/BfgMdL4FaNHp5zZpD7WMYG5sZUrCWQPEjXDwWS7M5q3F}{\texttt{BfgMdL4FaNHp5zZpD7WMYG5sZUrCWQPEjXDwWS7M5q3F}} & $0.089$ & $0.057$ \\
    \validator{Buonu} & \href{https://solscan.io/account/BuonuQoAR74GoMwCFhxKWVWWSGGt2wfbNmQ3cizaJ97G}{\texttt{BuonuQoAR74GoMwCFhxKWVWWSGGt2wfbNmQ3cizaJ97G}} & $0.011$ & $0.019$ \\
    \validator{CuStT} & \href{https://solscan.io/account/CuStTdKU5nWev5YKxMHyFjiHYG2CnjZ3rrPa8r1G2hTw}{\texttt{CuStTdKU5nWev5YKxMHyFjiHYG2CnjZ3rrPa8r1G2hTw}} & $0.004$ & $0.004$ \\
    \validator{DtdSS} & \href{https://solscan.io/account/DtdSSG8ZJRZVv5Jx7K1MeWp7Zxcu19GD5wQRGRpQ9uMF}{\texttt{DtdSSG8ZJRZVv5Jx7K1MeWp7Zxcu19GD5wQRGRpQ9uMF}} & -- & $0.072$ \\
    \validator{E5UXk} & \href{https://solscan.io/account/E5UXkzUxqEXpeDf3WsrMZHTs2ZSSBpAz7G4hpGwgRGDT}{\texttt{E5UXkzUxqEXpeDf3WsrMZHTs2ZSSBpAz7G4hpGwgRGDT}} & $0.115$ & $0.111$ \\
    \validator{HLXxk} & \href{https://solscan.io/account/HLXxkmjb47spcmbbKi3UCfZ2qmFY29t8MN562AEmh2Qh}{\texttt{HLXxkmjb47spcmbbKi3UCfZ2qmFY29t8MN562AEmh2Qh}} & $0.034$ & $0.036$ \\
    \validator{LFGGG} & \href{https://solscan.io/account/LFGGGJtnBLvq78DyMz1gTeedM6f8owck76qHThDABBC}{\texttt{LFGGGJtnBLvq78DyMz1gTeedM6f8owck76qHThDABBC}} & $0.006$ & $0.027$ \\
    \validator{Margu} & \href{https://solscan.io/account/MargusJeV9bkePFLWbbzRNsMVo3Re6h9wKB5Ago8Tfj}{\texttt{MargusJeV9bkePFLWbbzRNsMVo3Re6h9wKB5Ago8Tfj}} & $0.015$ & $0.015$ \\
    \validator{Mwz8V} & \href{https://solscan.io/account/Mwz8VgAEnPtfqS62r3ixrFiMJwnNfEwR141CGnsTo5k}{\texttt{Mwz8VgAEnPtfqS62r3ixrFiMJwnNfEwR141CGnsTo5k}} & $0.017$ & $0.017$ \\
    \validator{Sh1ro} & \href{https://solscan.io/account/Sh1ro1CaaVjNuihgNK6kay7jwcWzSqD2fdix6RNPaSh}{\texttt{Sh1ro1CaaVjNuihgNK6kay7jwcWzSqD2fdix6RNPaSh}} & $0.011$ & $0.009$ \\
    \validator{Topjg} & \href{https://solscan.io/account/TopjgY7N1fJdnW89S9fX6t7LF61nspgXGL1NpgAKhDG}{\texttt{TopjgY7N1fJdnW89S9fX6t7LF61nspgXGL1NpgAKhDG}} & $0.010$ & $0.015$ \\
    \validator{UZBmp} & \href{https://solscan.io/account/UZBmptMjMSQEPKm4WyUkJeAuvZSqTuNK3cQCKFqJcXT}{\texttt{UZBmptMjMSQEPKm4WyUkJeAuvZSqTuNK3cQCKFqJcXT}} & $0.006$ & $0.006$ \\
\bottomrule
\end{tabular}
\end{table*}

\begin{table*}[!t]
\setlength{\abovecaptionskip}{2pt}
\caption{The ten attacker custom programs that carry the most sandwiches (\cref{fig:program}).}
\label{tab:appd-prog}
\centering
\renewcommand{\arraystretch}{0.9}
\footnotesize
\setlength{\tabcolsep}{4pt}
\begin{tabular}{l l r r r}
\toprule
\textbf{ID} & \textbf{Program address} & \textbf{\#~Attackers} & \textbf{\#~Sandwich} & \textbf{Profit (\$)} \\
\midrule
    \texttt{Bgo4v} & \href{https://solscan.io/account/Bgo4vNe3vxRv37j8mmQarJo8vbjHEKgkhJDZzxiizBid}{\texttt{Bgo4vNe3vxRv37j8mmQarJo8vbjHEKgkhJDZzxiizBid}} & $23$ & $37{,}207$ & $164{,}899$ \\
    \texttt{6y45K} & \href{https://solscan.io/account/6y45KerAR8S4nfx7CDTpY8XWqqffduywhsHFLVUojh5U}{\texttt{6y45KerAR8S4nfx7CDTpY8XWqqffduywhsHFLVUojh5U}} & $10$ & $31{,}166$ & $89{,}945$ \\
    \texttt{4WYNb} & \href{https://solscan.io/account/4WYNb3xxJRVUadXRDE1q3FyzMdQ2zzzEijdR1S7pGLMu}{\texttt{4WYNb3xxJRVUadXRDE1q3FyzMdQ2zzzEijdR1S7pGLMu}} & $21$ & $27{,}731$ & $235{,}190$ \\
    \texttt{HawkG} & \href{https://solscan.io/account/HawkGoDqx9gTnU3MPWh5HLygM3hn5LRLvnKUxzPvtjwM}{\texttt{HawkGoDqx9gTnU3MPWh5HLygM3hn5LRLvnKUxzPvtjwM}} & $25$ & $25{,}542$ & $87{,}259$ \\
    \texttt{EpjnU} & \href{https://solscan.io/account/EpjnUueXY3MmZZw2n8FobumsJpZN6kTUB8mREr2SKXRW}{\texttt{EpjnUueXY3MmZZw2n8FobumsJpZN6kTUB8mREr2SKXRW}} & $1$ & $21{,}534$ & $195{,}987$ \\
    \texttt{ZEPHY} & \href{https://solscan.io/account/ZEPHYRbbb4H6wymVkYKQNZVCPw5LcQGaNcwxCePxiR7}{\texttt{ZEPHYRbbb4H6wymVkYKQNZVCPw5LcQGaNcwxCePxiR7}} & $5$ & $13{,}315$ & $136{,}915$ \\
    \texttt{GxkuF} & \href{https://solscan.io/account/GxkuFR1WtkniWPT5xpf4FVqgD929WgFHyy8F82oMuoce}{\texttt{GxkuFR1WtkniWPT5xpf4FVqgD929WgFHyy8F82oMuoce}} & $2$ & $9{,}621$ & $274{,}777$ \\
    \texttt{4bwoP} & \href{https://solscan.io/account/4bwoPeP9UTEF7evUR6jkLZP4RbEJr2mULfxiMTa11mQG}{\texttt{4bwoPeP9UTEF7evUR6jkLZP4RbEJr2mULfxiMTa11mQG}} & $1$ & $9{,}606$ & $267{,}108$ \\
    \texttt{69f3W} & \href{https://solscan.io/account/69f3WXVx1JXRTZ5aELcjvi46GWGvd6iHmkoyAPiPQyoU}{\texttt{69f3WXVx1JXRTZ5aELcjvi46GWGvd6iHmkoyAPiPQyoU}} & $1$ & $9{,}249$ & $266{,}300$ \\
    \texttt{Ree1e} & \href{https://solscan.io/account/Ree1er4BCisdLLLYmqSb39KZtZ2LL4moSb1mtmPx5pG}{\texttt{Ree1er4BCisdLLLYmqSb39KZtZ2LL4moSb1mtmPx5pG}} & $6$ & $7{,}035$ & $72{,}637$ \\
\bottomrule
\end{tabular}
\end{table*} 
\end{document}